\documentclass[a4paper,11pt]{article}
\pdfoutput=1 
\usepackage{jheppub} 

\usepackage[T1]{fontenc} 

\pdfoutput=1
\usepackage{amsmath,amssymb}
\usepackage{amsfonts}
\usepackage{bm,bbm}
\usepackage{graphicx}
\usepackage{mathrsfs}
\usepackage{slashed}
\usepackage{booktabs}
\usepackage{tabu}
\usepackage[dvipsnames]{xcolor}
\usepackage[normalem]{ulem}
\usepackage{tikz}
\usepackage{soul}

\usepackage{hyperref}
\hypersetup{colorlinks,citecolor= blue,linkcolor= blue, urlcolor=blue}

\usepackage{amsmath}
\usepackage{bbm}
\usepackage{amsfonts}
\usepackage{amssymb}
\usepackage{latexsym}
\usepackage{graphicx}
\usepackage[english]{babel}
\usepackage{multirow}
\usepackage{float}
\usepackage{url}
\usepackage{slashed}
\usepackage{xcolor} 
\usepackage{array}
\usepackage{cases}
\usepackage{subfigure}
\usepackage{cancel}

\newcommand{\be}{\begin{equation}}
\newcommand{\ee}{\end{equation}}
\newcommand{\ba}{\begin{array}}
\newcommand{\ea}{\end{array}}
\newcommand{\bea}{\begin{eqnarray}}
\newcommand{\eea}{\end{eqnarray}}

\usepackage{ulem,fancyvrb}
\usepackage{xcolor}

\begin{document}

\title{Supernova Probes of Dark Photons via Lepton Coalescence}

\author[a]{Changqian Li,}
\author[a]{Zuowei Liu,}
\author[a]{Wenxi Lu,}
\author[a]{Zicheng Ye}

\affiliation[a]{Department of Physics, Nanjing University, Nanjing 210093, China}

\emailAdd{changqianli@smail.nju.edu.cn}
\emailAdd{zuoweiliu@nju.edu.cn}
\emailAdd{luwenxi@smail.nju.edu.cn}
\emailAdd{zichengye@smail.nju.edu.cn}

\abstract{We investigate supernova constraints on dark photons by including lepton-antilepton coalescence (inverse decay) as a dark photon production mechanism in the supernova core, in addition to proton bremsstrahlung and semi-Compton scattering. We find that electron-positron coalescence becomes the dominant production channel for dark photon masses above about 100 MeV in the absence of pionic processes, and that muon-antimuon coalescence provides a contribution comparable to that of electron-positron coalescence for dark photon masses above about 250 MeV. The inclusion of these two production channels significantly strengthens the constraints from low-energy supernovae, extending their mass reach from about 350 MeV to about 550 MeV and probing previously unexplored parameter space. We also find that lepton-antilepton coalescence strengthens the SN 1987A cooling constraints at high masses. Our findings highlight the importance of lepton-antilepton coalescence in supernova probes of dark photons.}

\maketitle

\section{Introduction}

Dark photons (DPs), the gauge bosons of an additional 
Abelian gauge symmetry, provide a simple 
renormalizable portal between the dark sector and 
the Standard Model (SM) sector 
\cite{Holdom:1985ag,Foot:1991kb, Feldman:2007wj}. 
For DP masses well below the electroweak scale,  
mixing with the SM hypercharge gauge boson induces 
a coupling predominantly to the electromagnetic current. 
This interaction enables massive DPs to be 
produced in terrestrial experiments, 
astrophysical environments and the early Universe, 
providing complementary probes of their masses and couplings  
\cite{Alexander:2016aln,Fabbrichesi:2020wbt,Caputo:2026pdw}. 
The hot and dense cores of 
core-collapse supernovae (SNe) 
are particularly sensitive to 
feebly interacting particles 
with sub-GeV masses, including DPs
\cite{Raffelt:1996wa}.

SN constraints on particles beyond the SM are derived based on the 
condition that 
their effects on SN evolution remain consistent with observations. 
A widely used criterion is the SN cooling limit, 
which requires that the rate of additional energy loss from the core 
should not exceed that due to neutrino emission, 
so as not to spoil the agreement with the observed SN1987A neutrino signal \cite{Raffelt:1996wa}. 
The SN cooling limit has been applied to place 
stringent constraints on DPs 
\cite{Dent:2012mx,Kazanas:2014mca,Rrapaj:2015wgs,Chang:2016ntp,Hardy:2016kme,Sung:2019xie,Sung:2021swd,Shin:2022ulh,Caputo:2025avc,Wang:2026zaq}.
A complementary calorimetric criterion uses 
the explosion energy, inferred from electromagnetic observations: 
energy deposited by new particles in the SN mantle must not 
exceed the explosion energy \cite{Falk:1978kf,Sung:2019xie}.  
This requirement is especially restrictive 
for low-energy supernovae (LESNe), whose explosion energies 
can be as small as $10^{50}$ erg \cite{Caputo:2022mah}. 
The LESN explosion energy constraint has been applied to 
a broad range of feebly interacting particles (including DPs) 
\cite{Caputo:2022mah,Lella:2022uwi,Chauhan:2023sci,Carenza:2023old,Chauhan:2024nfa,Fiorillo:2024upk,Lella:2024dmx,Alda:2024cxn,Li:2024pcp,Fiorillo:2025yzf,Fiorillo:2025sln,Huang:2025rmy,Huang:2025xvo,Caputo:2025avc,Joseph:2026nut,Wang:2026zaq}. 
Complementary SN constraints on DPs 
can be derived from electromagnetic signatures outside the progenitor, 
including 
prompt $\gamma$-ray emission from SN~1987A 
(with contributions from fireballs induced by DP decays) 
\cite{Kazanas:2014mca,DeRocco:2019njg,Caputo:2025aac,Caputo:2025avc}, 
the Galactic 511 keV gamma-ray line 
arising from the annihilation of positrons 
injected by DPs produced in SNe 
\cite{Calore:2021lih}, 
and optical emission from the DP-heated circumstellar medium 
surrounding supernova SN 2023ixf \cite{Cheng:2026ugs}. 
Additional constraints arise from requiring 
that DP emission from the gain layer does not impede shock revival
\cite{Caputo:2025aac}.

One of the central ingredients in SN constraints on DPs 
is the production rate via the proton bremsstrahlung (PB) process, 
$np\to npA'$, 
which dominates DP production in much of the low-mass regime. 
Considerable effort has consequently been devoted 
to calculating this process reliably, and then deriving SN constraints. 
Early calculations of DP emission from nucleon collisions used the
one-pion-exchange (OPE) approximation for the nucleon-nucleon
interaction \cite{Dent:2012mx} (see also Ref.~\cite{Mahoney:2017jqk}). 
However, as pointed out in Ref.~\cite{Rrapaj:2015wgs}, 
in SN cores with a typical temperature of 30 MeV, 
the OPE approximation tends to overestimate the PB rate by a factor of a few. 
Thus, Ref.~\cite{Rrapaj:2015wgs} 
instead employed the soft-radiation
approximation (SRA), which relates the emission rate to experimentally
determined nucleon-nucleon elastic scattering cross sections. 
Using experimental scattering data 
reduces the dependence on the theoretical modeling of the nuclear interaction, 
although the SRA requires the emitted energy to be small compared 
with the nucleon collision energy.

Another important aspect of deriving SN constraints on DPs is 
the proper treatment of plasma effects. 
Refs.~\cite{Chang:2016ntp,Hardy:2016kme} incorporated in-medium
photon-DP mixing, which substantially modifies DP production  
for masses comparable to or below the characteristic plasma frequency, 
typically of order 10 MeV in the SN core. 
These effects include low-mass suppression and resonant enhancement, 
with different behavior for the longitudinal and transverse modes. 
Ref.~\cite{Chang:2016ntp} also included semi-Compton scattering,
$\gamma e^-\to e^-A'$, as a DP production channel. 
Constraints on DPs based on the explosion-energy argument were derived in 
Refs.~\cite{Sung:2019xie,Caputo:2025avc,Wang:2026zaq}, 
including LESN bounds in Refs.~\cite{Caputo:2025avc,Wang:2026zaq}. 
Note that Refs.~\cite{Sung:2019xie,Caputo:2025avc} 
considered PB and semi-Compton processes, 
whereas Ref.~\cite{Wang:2026zaq} considered only PB for DP production.

Although PB and semi-Compton scattering provide leading contributions 
to DP production in SN cores at low masses, 
lepton-antilepton coalescence (inverse decay) 
can become dominant at high masses.  
This includes both electron-positron coalescence and 
$\mu^+ \mu^-$ coalescence. 
The high temperatures and large electron chemical potential 
in SN cores support appreciable muon and anti-muon populations \cite{Bollig:2017lki}. 
Note that electron-positron coalescence 
has been studied for DP production in
massive stars before core collapse
\cite{Rrapaj:2019eam,Cheng:2026wwj} 
and in SN cores for a dark sector model 
containing both a DP and a dark fermion 
\cite{Sung:2021swd}. 
Note that Ref.~\cite{Sung:2021swd} also presented SN cooling 
constraints on the minimal DP model for comparison.
However, the impact of lepton coalescence on 
LESN constraints on high-mass DPs remains to be assessed.  
Furthermore, to our knowledge, muon-antimuon coalescence 
has not been studied for DP production in SN cores, 
and its implications for both SN cooling and LESN constraints remain unexplored.

In this work, we study SN constraints on DPs by including both
$e^+e^-\to A'$ and $\mu^+\mu^-\to A'$ in addition to PB and
semi-Compton production. 
To our knowledge, this is the first study of muon-antimuon
coalescence as a source of DPs in SN cores. 
The explosion energy of LESNe is about three orders of 
magnitude smaller than the total energy 
carried away by neutrinos in a SN, 
which is of order $10^{53}$ erg. 
For high-mass DPs that predominantly decay in the mantle
in the parameter space of interest, LESN constraints can therefore
be more restrictive than those derived from the SN cooling argument.
We focus on LESN constraints and compute
the DP production and absorption rates in the SN medium
to determine the energy deposited in the SN mantle. 
We find that lepton-antilepton coalescence dominates DP production
in the high-mass regime, 
and including the lepton-antilepton coalescence channels extends the
LESN mass reach from approximately $350\,\mathrm{MeV}$ to
$550\,\mathrm{MeV}$.
We note in passing that the inclusion of lepton coalescence 
is also expected to have important implications 
for other SN constraints on DPs, 
beyond the LESN and cooling limits.

\section{Dark photon model}
\label{sec:model}

In our analysis, 
we consider a dark photon (DP) model 
in which the Standard Model (SM) gauge group 
is extended by an additional $U(1)_X$ factor. 
The new Lagrangian terms beyond the SM are 
\begin{equation}
\Delta \mathcal{L}=
-\frac{1}{4}X^{\mu\nu} X_{\mu\nu} 
-\frac{\tilde \epsilon}{2} B^{\mu\nu} X_{\mu\nu} 
+ \frac{1}{2}m_{X}^2 X^\mu X_\mu, 
\label{eq:model:L}
\end{equation}
where 
$X_\mu$ is the new $U(1)_X$ gauge boson in the hidden sector,  
$X_{\mu\nu} = \partial_\mu X_\nu - \partial_\nu X_\mu$, 
$\tilde \epsilon$ is the kinetic mixing parameter, 
$m_X$ is the mass of the $X$ boson, and 
$B_{\mu\nu} = \partial_\mu B_\nu - \partial_\nu B_\mu$ 
with 
$B_\mu$ being the hypercharge gauge boson in the SM. 
The $m_X$ parameter can arise either from a Higgs mechanism 
in the hidden sector, 
or from the Stueckelberg mechanism 
\cite{Kors:2005uz,Feldman:2006ce,Feldman:2006wb,Cheung:2007ut,Feldman:2007wj,Du:2019mlc,Du:2021cmt}. 
\footnote{Alternatively, one can 
introduce off-diagonal mass-matrix entries 
between the two Abelian gauge bosons, which   
effectively play the role of $\tilde\epsilon$ \cite{Feldman:2007wj}.}

The kinetic mixing term 
in Eq.~\ref{eq:model:L}
can be removed via a GL(2) transformation 
of the two gauge bosons; 
one possible choice is  
\begin{align}
\begin{pmatrix}
X_\mu  \\ B_\mu    
\end{pmatrix}
\to 
\frac{1}{\sqrt{1-\tilde{\epsilon}^2}} 
\begin{pmatrix}
1 & 0 \\ 
-\tilde{\epsilon} & {\sqrt{1-\tilde{\epsilon}^2}} 
\end{pmatrix}
\begin{pmatrix}
X_\mu  \\ B_\mu    
\end{pmatrix}. 
\end{align}
Other GL(2) transformations that yield canonical kinetic terms 
are related by SO(2) transformations. 
Subsequent diagonalization of the mass matrix of the three neutral gauge bosons 
($X_\mu$, $B_\mu$, and $A^3_\mu$ where $A^3_\mu$ is the neutral component of 
the SU(2)$_L$ gauge bosons) 
fixes the one degree of freedom in the SO(2) transformation 
and leads to three mass eigenstates: 
a massless photon, the massive $Z$ boson, 
and a massive vector boson denoted by $A'$ \cite{Feldman:2007wj}.

For $m_X \ll m_Z$ and $|\tilde{\epsilon}| \ll 1$,
the $A'$ boson couples to SM fermions primarily via
\begin{equation}
{\cal L}_{\rm int} 
\simeq 
\epsilon \, e \, Q_f \, A'_\mu \bar f \gamma^\mu f, 
\label{eq:L:int}
\end{equation}
where 
$f$ is the SM fermion, 
$Q_f$ is the electric charge, 
$e$ is the QED coupling constant, and 
$\epsilon \simeq \tilde \epsilon \cos \theta_W$. 
\footnote{In the limit $m_X \ll m_Z$, 
both the axial-vector couplings and the 
electric-charge-independent parts of the 
vector couplings to charged SM fermions  
are suppressed by $\mathcal{O}((m_X/m_Z)^2)$ 
relative to the 
electric-charge-proportional parts of the vector couplings. 
Neutrino couplings arise only through these subleading terms.}  
Because the vector couplings are  
proportional to the electric charges of the SM fermions, 
$A'$ is referred to as the dark photon.
In the sub-GeV mass regime with $\epsilon \ll 1$, 
the mass of $A'$ is given by 
$m_{A'} \simeq m_X$.

In plasma environments such as stellar cores, 
mixing between the DP and the in-medium photon 
modifies the effective coupling relevant for DP production. 
At leading order in $\epsilon$, 
the production amplitude for an on-shell DP 
in the plasma can be written as 
\cite{An:2013yfc,Hardy:2016kme,Li:2023vpv} 
\footnote{We will use $K^2=m_{A'}^2$ throughout the paper 
since we primarily study on-shell DP production 
in our analysis.}
\begin{equation} 
{\cal M}_a =
\frac{\epsilon  m_{A'}^2}{m_{A'}^2-\Pi_a} 
e \, Q_f \, 
J_\mu \epsilon_a^{\mu *}
\equiv 
(\epsilon_m)_a \,  e \, Q_f \, 
J_\mu \epsilon_a^{\mu *}, 
\label{eq:effective:L}
\end{equation}
which defines the effective in-medium 
mixing parameter 
$(\epsilon_m)_a$ for a given polarization mode $a=(\pm,L)$ 
with $\pm$ and $L$ denoting the transverse and longitudinal 
modes, respectively. 
Here, $\epsilon_a^\mu$ denotes the DP polarization vector, 
$\Pi_a$ is the corresponding photon polarization function in the medium, 
and $J^\mu$ is the SM fermion current 
corresponding to $\bar f \gamma^\mu f$. 
The transverse and longitudinal polarization vectors are 
given by 
\begin{align}
\epsilon_\pm^\mu & = \frac{1}{\sqrt{2}} 
(0,1, \mp i,0), 
\\
\epsilon_L^\mu & = \frac{1}{\sqrt{K^2}} 
(k,0,0,\omega),   
\label{eq:polarization:vector:1}
\end{align} 
where $K^\mu = (\omega,{\bf k})$ is the four-momentum of the 
DP, and $k\equiv |{\bf k}|$. 
\footnote{We will adopt the following convention 
throughout the paper: 
uppercase letters denote four-momentum 
and lowercase letters denote three-momentum. 
For the latter, we use boldface for 
vectors and 
nonbold symbols for their magnitudes.
For example, 
for the four-momentum $K^\mu\equiv (\omega, {\bf k})$ of the DP,  
$k\equiv|\mathbf{k}|$ denotes the magnitude of the three-momentum.}
The two transverse polarization functions 
are identical and are denoted by $\Pi_T$: 
$\Pi_+ = \Pi_- \equiv \Pi_T$. 
In the analysis of on-shell DP production from various 
processes, the following  
spin sum rules may be employed to simplify the squared matrix elements:  
\begin{align}
P_L^{\mu\nu} & 
\equiv 
\epsilon_L^\mu\epsilon_L^{\nu\ast} 
\to 
\frac{m_{A'}^2}{k^2}g^{\mu0}g^{\nu0}.
\label{eq:sum:pol:l}
\\ 
P_T^{\mu\nu} & 
\equiv 
\sum_{\lambda=\pm}\epsilon_\lambda^\mu\epsilon_\lambda^{\nu\ast} 
\to 
-g^{\mu\nu}-\frac{m_{A'}^2}{k^2}g^{\mu0}g^{\nu0}, 
\label{eq:sum:pol:t}
\end{align}
where the Ward identity has been used.

\section{DP production in the SN core}
\label{sec:DP:production}

In this section, 
we compute the DP flux produced in the SN core. 
We consider the following four production mechanisms: 
(1) lepton-antilepton 
coalescence (also known as ``inverse decay''), 
$e^+\, e^- \to A'$ or $\mu^+\, \mu^- \to A'$, 
(2)  proton bremsstrahlung, 
$p\, n \to p\, n\, A'$, 
(3)  semi-Compton scattering, 
$e^-\, \gamma \to  e^-\, A'$,
and 
(4)  pionic processes, 
$\pi^-\, p \to n\, A'$.  
The Feynman diagrams for the four processes are shown 
in Figs.~(\ref{fig:diagram:lepton:ann},  
\ref{fig:diagram:proton:bremsstrahlung}, 
\ref{fig:diagram:semi-Compton}, 
\ref{fig:diagram:pion}), respectively. 
Given the substantial theoretical uncertainties 
associated with the pionic contribution \cite{Fiorillo:2025gnd,Candon:2025sdm, Fore:2023gwv}, 
we discuss its calculation and impact on the LESN constraints 
separately in Appendix~\ref{appendix:pionic:process}. 
Although muon-antimuon coalescence has not been considered  
in previous analyses, we find that its contribution to DP production is 
comparable to that of electron-positron coalescence for high-mass DPs 
and that lepton-antilepton coalescence dominates DP production for 
$m_{A'}\gtrsim 140~\mathrm{MeV}$.

\subsection{Lepton-antilepton coalescence}
\label{sec:coalescence:process}

\begin{figure}
    \centering
    \includegraphics[width=0.4 \textwidth]{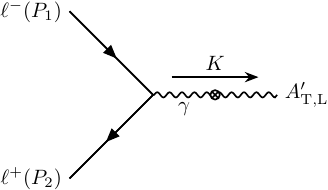}
    \caption{DP production via   
    the lepton-antilepton coalescence process, 
    $\ell^-(P_1) + \ell^+(P_2) \to A'(K)$, 
    where $\ell$ can be either $e$ or $\mu$, and 
    $T$ and $L$ denote transverse and longitudinal modes, respectively. 
    In this Feynman diagram (as well as in other diagrams 
    involving the DP), a cross is inserted on the DP-photon line 
    to indicate that  
    the mixing between the DP and the photon 
    is properly taken into account 
    when computing the DP production rates.}
    \label{fig:diagram:lepton:ann}
\end{figure}

We first discuss the 
lepton-antilepton coalescence process 
for the DP production, 
which includes both the 
$e^+e^-$ coalescence 
and the $\mu^+\mu^-$ coalescence processes. 
Fig.~\ref{fig:diagram:lepton:ann} shows 
the Feynman diagram for the 
lepton-antilepton coalescence process, 
$\ell^- (P_1) + \ell^+ (P_2) \to A' (K)$, 
where 
$P_1$ ($P_2$) is 
the four-momentum of $\ell^-$ ($\ell^+$).

In SN cores, electrons are degenerate and ultrarelativistic. 
In the strongly degenerate limit $T\ll\mu_e$,
their average energy is 
$\langle E_{e^-}\rangle \simeq (3/4) \mu_e$ 
\cite{Kolb:1990vq}. 
Positrons, on the other hand, are ultrarelativistic and nondegenerate; 
for $\mu_e\gg T$, the positron occupation function  
can be approximated by the Boltzmann distribution, 
leading to an average energy 
$\langle E_{e^+}\rangle \simeq 3T$. 
For example, 
the one-zone model in Ref.~\cite{Caputo:2022mah} 
adopts a temperature $T = 30$~MeV, 
a baryon density $n_B = 0.18$~fm$^{-3}$, 
and a proton fraction is $Y_p = 0.15$. 
Neglecting the net charge carried by muons,
charge neutrality gives an electron chemical potential
of $\mu_e\simeq167$ MeV.
For these parameters, using the full Fermi-Dirac distributions
gives an average electron energy
$\langle E_{e^-}\rangle\simeq 160$ MeV
and an average positron energy
$\langle E_{e^+}\rangle\simeq 90$ MeV. 
The average electron energy in this example
is considerably larger than the strongly degenerate
limit of $(3/4)\mu_e\simeq125$ MeV
due to appreciable finite-temperature corrections.
Note that although a large electron chemical potential
suppresses the positron abundance,
it also implies a high average electron energy,
allowing electron-positron collisions to reach
sufficiently high center-of-mass energies
to produce heavy DPs.

The DP production rate per unit volume 
in the lepton-antilepton coalescence process, 
$\ell^+ \ell^- \to A'$, 
is given by 
\begin{equation}
\frac{dN_a^{\rm ann}}{dVdt}=
\int  d\Pi_{\ell^-}d\Pi_{\ell^+}d\Pi_{A'} 
f_{1}f_{2}\sum_{{\rm spins}}
|\mathcal{M}_a^{\rm ann}|^2 
(2\pi)^4\delta^{(4)}(P_1+P_2-K),
\label{eq:DP:rate:lepton:ann}
\end{equation}
where $d\Pi_i=d^3p_i(2\pi)^{-3}(2E_i)^{-1}$, 
$f_1$ $(f_2)$ is the Fermi-Dirac distribution 
for the initial lepton (anti-lepton), 
$\mathcal{M}_a^{\rm ann}$ is the matrix element, and 
the subscript $a$ is the photon/DP 
polarization mode with 
$a = T\, (L)$ denoting the transverse (longitudinal) mode. 
The Fermi-Dirac distribution for lepton and anti-lepton 
is 
\begin{equation}
f(E) = \frac{1}{e^{(E\mp\mu)/T}+1}, 
\end{equation}
where 
$E$ is the energy, 
$T$ is the temperature, and 
$\mu$ is the electron/muon chemical potential. 
The minus (plus) sign pertains to the 
lepton (anti-lepton) case. 
Note that in the SN environment, 
$T$ and $\mu$ are functions of the 
radial coordinate $r$. 
In our analysis, we use 
SFHo-18.8 profiles at $t_{\rm pb}=1$ s for 
the temperature and chemical potentials
\cite{Bollig:2020xdr,CCSNarchive}.

Although there are six independent integration variables 
in the phase space integration of the two initial particles, 
the isotropy of the medium implies that the integrand
depends only on the energies of two initial particles 
and the relative angle between their momenta. 
The other three variables in the phase space integral 
correspond to integration symmetries 
and can be integrated over trivially, 
leading to a factor of $8\pi^2$: 
\begin{equation}
d^3p_1d^3p_2=8\pi^2 |\mathbf{p}_1||\mathbf{p}_2| 
E_1 E_2 dE_1 dE_2 d\cos\theta,
\label{eq1:Jacobian}
\end{equation}
where $\theta$ is the angle between $\mathbf{p}_1$ and $\mathbf{p}_2$. 
It is convenient to introduce 
$E_\pm = E_1 \pm E_2$ and $K=P_1+P_2$, 
so that \cite{Chu:2019rok, Edsjo:1997bg}
\begin{equation}
	d^3p_1d^3p_2=2\pi^2E_1E_2dE_+dE_-dK^2.
    \label{eq:240717eq5.21}
\end{equation}
For the process 
$\ell^- (P_1) + \ell^+ (P_2) \to A' (K)$, 
one has $E_+=\omega$. 
Thus, the phase-space integral becomes 
\begin{align}
\int  d\Pi_{\ell^-}d\Pi_{\ell^+}d\Pi_{A'}(2\pi)^4\delta^{(4)}(P_1+P_2-K)
= \frac{1}{64\pi^3}
\int_{m_{A'}}^\infty 
d\omega 
\int_{-E_m}^{E_m}dE_-, 
\end{align} 
where 
$E_m=k\sqrt{1-4{m_\ell^2}/{m_{A'}^2}}$ 
with $k=\sqrt{\omega^2-m_{A'}^2}$. 
The integration limits on $E_-$ can be obtained via    
the momentum conservation condition 
${\bf p}_1 + {\bf p}_2 = {\bf k}$, 
with both extrema occurring when the initial momenta are collinear.

In the SN core, 
electrons receive significant plasma corrections 
so that the in-medium electron mass deviates 
substantially from its vacuum value. 
The in-medium electron mass in supernovae 
was derived in Ref.~\cite{Hardy:1998if}; 
see also Refs.~\cite{Chu:2019rok,Li:2024pcp}. 
For the degenerate and relativistic plasma 
in the SN core, 
the in-medium electron mass can also be well approximated by 
\cite{Braaten:1991hg,Carenza:2021pcm,Ferreira:2022xlw}:
\begin{equation}
m_e^R=\frac{m_e^0}{\sqrt{2}}
+\sqrt{\frac{(m_e^0)^2}{2}
+\frac{\alpha}{\pi}(\mu_e^2+\pi^2T^2)}, 
\label{eq:Effectivemass}
\end{equation}
where 
$T$ is the temperature,  
$\mu_e$ is the electron chemical potential, and 
$m_e^0 = 0.511$ MeV is the electron mass in vacuum. 
Note that Eq.~\eqref{eq:Effectivemass} is applicable  
only in the relativistic regime, 
and formally approaches $\sqrt{2}m_e^0$ 
in the limit $T \to 0$ and 
$\mu_e \to 0$, 
which signals the breakdown of the approximation 
in this non-relativistic 
regime.
Since the temperature and the various particle 
densities outside the SN core drop rapidly, 
for the in-medium electron mass in our analysis, 
we use $m_e^R$ for $r<R_c$, 
and $m_e^0$ for $r>R_c$.

We next compute the matrix element for the 
lepton-antilepton coalescence process.
The matrix element for the diagram shown in 
Fig.~\ref{fig:diagram:lepton:ann} 
is given by 
\begin{equation}
i\mathcal{M}_a^\mathrm{ann}=
\bar{v}(P_2)(-ie\gamma_\mu)u(P_1)\frac{i}{K^2-\Pi_a}
(i\epsilon m_{A'}^2)
\epsilon_a^{\mu *}(K). 
\end{equation} 
The squared matrix element, 
summed over the initial spins, is
\begin{equation}
\sum_\mathrm{spins}|\mathcal{M}_a^\mathrm{ann}|^2
=8\pi\alpha 
|(\epsilon_m)_a|^2
\mathcal{T}_a m_{A'}^2,
\label{eq:SquaredMatrixElementforAnn}
\end{equation} 
where $\alpha=e^2/(4\pi)$, 
\begin{equation}
|(\epsilon_m)_a|^2=
\frac{\epsilon^2}
{(1-\mathrm{Re}\Pi_a/m_{A'}^2)^2
+(\mathrm{Im}\Pi_a/m_{A'}^2)^2} 
\label{eq:effectivemixingangle}
\end{equation}
is the effective mixing angle \cite{An:2013yfc}, and 
\begin{align}
\mathcal{T}_T &\equiv 
1+ 
\frac{E_-^2 }{\omega^2-m_{A'}^2}
+4\frac{m_\ell^2}{m_{A'}^2}, 
\label{eq:Tt}
\\
\mathcal{T}_L &\equiv 
1-
\frac{E_-^2}{\omega^2-m_{A'}^2}.  
\label{eq:Tl}
\end{align}
Note that $\mathcal{T}_T$ contains 
contributions from both transverse modes.
The real part 
of the photon polarization function,
$\mathrm{Re}\Pi_a$,
is calculated following
Ref.~\cite{Braaten:1993jw},
while the imaginary part,
$\mathrm{Im}\Pi_a$, 
is obtained
from DP production
and absorption processes, including 
$e^+e^-\leftrightarrow A'$,
$\mu^+\mu^-\leftrightarrow A'$,
$pn\leftrightarrow pnA'$,
and
$e^-\gamma\leftrightarrow e^-A'$. 
Details of the calculations of $\mathrm{Re}\Pi_a$
and
$\mathrm{Im}\Pi_a$ are provided in Appendix \ref{app:polarization:tensor}.

Thus, the DP  
production rate 
per unit volume 
per unit energy 
given in 
Eq.~\eqref{eq:DP:rate:lepton:ann} can be 
rewritten as
\begin{equation}
\frac{dN_a^\mathrm{ann}}{dVdtd\omega} = 
\frac{\alpha m_{A'}^2}{8\pi^2}
|(\epsilon_m)_a|^2
\int_{-E_m}^{E_m} 
dE_- 
f_1\left(\frac{\omega+E_-}{2}\right) 
f_2\left(\frac{\omega-E_-}{2}\right) 
\mathcal{T}_a, 
\label{eq:DP:rate:lepton:ann:final}
\end{equation}
where 
$\mathcal{T}_a$ are given in 
Eqs.~\eqref{eq:Tt} and \eqref{eq:Tl}, and 
$|(\epsilon_m)_a|^2$
is given in 
Eq.~\eqref{eq:effectivemixingangle}.

\subsection{Proton bremsstrahlung}
\label{sec:pb:process}

\begin{figure}
    \centering
    \includegraphics[width=0.4 \textwidth]{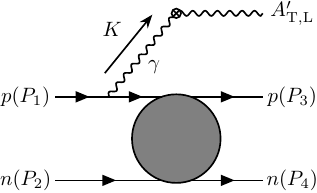}
    \caption{DP production via the proton bremsstrahlung process:
    $p (P_1) + n (P_2) \to A' (K) + p (P_3) + n (P_4)$, where $p$ is proton and $n$ is neutron.}
    \label{fig:diagram:proton:bremsstrahlung}
\end{figure}

In this section we compute the DP flux 
arising from the proton bremsstrahlung process. 
Two scattering channels contribute,  
$pn\to pnA'$ and $pp\to ppA'$, 
where $p$ and $n$ denote the proton and neutron, respectively.  
The former dominates over the latter because 
the proton number density is much smaller than 
the neutron number density in the SN core.
For example,  
the proton-to-baryon ratio in the SN core is 0.15 
in the one-zone model used in Ref.~\cite{Caputo:2022mah}. 
In addition, 
in the $pn\to pnA'$ channel, 
DPs couple to the dipole current, 
whereas in the $pp\to ppA'$ channel  
they couple to the quadrupole current, 
which is suppressed relative to the dipole current case 
\cite{Rrapaj:2015wgs}.
Thus, in our analysis, we focus on 
the $pn\to pnA'$ process; 
the corresponding diagram is 
shown in 
Fig.~\ref{fig:diagram:proton:bremsstrahlung}.

Refs.~\cite{Rrapaj:2015wgs, Chang:2016ntp} used 
the soft radiation approximation (SRA)  
to compute the DP production rate 
in the bremsstrahlung process. 
The DP production rate per unit volume per unit energy 
in the bremsstrahlung process within the SRA  
is given by 
\cite{Chang:2016ntp}
\begin{equation}
\frac{dN_a^\mathrm{pb}}{dVdtd\omega}
= 
\left[g_a\left(\frac{m_{A'}}{\omega}\right)^n 
|(\epsilon_m)_a|^2 \right] 
\times 
\frac{8n_n n_p\alpha T^{3/2}k} 
{3(\pi m_N)^{3/2}\omega^2} 
\int_{\omega/T}^\infty dxe^{-x}x^2\sigma_{np}^T(xT), 
\label{eq:np:production:main} 
\end{equation} 
where 
$n_n$ $(n_p)$ is the number density of neutrons (protons), 
$m_N=939$ MeV is the nucleon mass,   
$n=0 (2)$ and $g_a=2 (1)$ for $a=T(L)$, and 
$\sigma_{np}^T$ is the transport cross section for 
the $np\to np$ scattering. 
In our analysis, we follow Refs.~\cite{Rrapaj:2015wgs,Chang:2016ntp} 
by using the experimental data on the 
total elastic scattering cross section as input 
for $\sigma_{np}^T$: specifically,
we use data from figure 3 of Ref.~\cite{Rrapaj:2015wgs} 
for $E_{\rm cm}>1~{\rm MeV}$ and 
figure 2 of Ref.~\cite{Brown:2018jhj}  
for $E_{\rm cm}<1~{\rm MeV}$. 
In our main analysis, we use 
Eq.~\eqref{eq:np:production:main} 
to compute the DP rate in the 
proton bremsstrahlung process.

\subsection{Semi-Compton scattering}
\label{sec:compton}

\begin{figure*}
    \centering
    \includegraphics[width=0.4\textwidth]{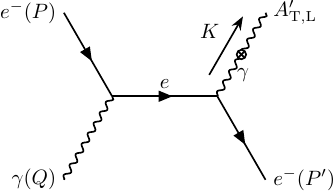}
    \hspace{0.02\textwidth}
    \includegraphics[width=0.4\textwidth]{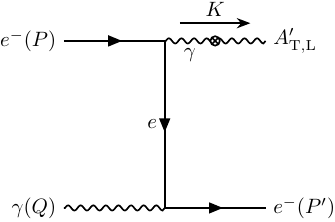}
    \caption{DP production via semi-Compton scattering,  
    $e^- (P) + \gamma (Q) \to e^- (P') + A' (K)$: 
    $s$-channel (left) and $u$-channel (right). 
    Note that Compton processes with other heavy charged particles (proton, muon, and $\pi^-$)
    are suppressed by their larger masses.} 
    \label{fig:diagram:semi-Compton}
\end{figure*}

In this section, we compute the DP 
production rate from semi-Compton scattering. 
The Feynman diagrams for the semi-Compton process 
are shown in Fig.~\ref{fig:diagram:semi-Compton}. 
The DP production and absorption rates 
from semi-Compton scattering 
have been investigated in previous works:
Ref.~\cite{Chang:2016ntp} presents an empirical formula
for the DP absorption rate
inside the SN core, 
and Ref.~\cite{Caputo:2025avc} 
calculates the DP absorption rate in the degenerate limit
($\mu_e\gg T$)
and the classical limit
($T\gg\mu_e$)
in the mantle region. 
Recently, the production rates of axions 
(or axion-like particles) 
in SNe via the semi-Compton process 
have been computed for 
electron couplings \cite{Fiorillo:2025sln}, 
where all the particles are assumed to be relativistic,
and for lepton-flavor-violating couplings 
with electrons and muons 
\cite{Li:2025beu,Huang:2025xvo}, 
where the initial state photon is assumed to be relativistic.

For the DP production rate in the SN core, 
we adopt the relativistic approximation of Ref.~\cite{Fiorillo:2025sln}, 
in which
all the particles in the process are assumed to be relativistic.
In this case, the DP production rate per unit volume per unit energy 
is approximated by 
\begin{equation}
\frac{dN^\mathrm{sC}}{dVdtd\omega}=
\frac{|(\epsilon_m)_T|^2 e^4}{8\pi^5}\int_0^\infty dq\; 
{\rm min}\left[\frac{\omega}{q}, 1\right] 
\frac{q(\omega-q)}{(e^{q/T}-1)\left[e^{(\omega-q)/T}-1\right]}, 
\label{eq:semicompton:energy:spectrum}
\end{equation} 
where we have also assumed $q\ll p$ following Ref.~\cite{Fiorillo:2025sln}. 
Treating the incoming photon as relativistic
is justified because 
the average photon energy is 
$\sim 3T\approx100$ MeV, 
which 
is significantly larger than 
the photon effective mass, which is of
the order of the plasma frequency
$\omega_p\sim10$ MeV. 
We adopt the approximation of Ref.~\cite{Fiorillo:2025sln} 
instead of the empirical formula of Ref.~\cite{Chang:2016ntp} 
because the former agrees more closely with 
our exact calculation, 
as shown in Fig.~\ref{fig:Comparison:SemiCompton:inthecoreandmantle}.

For the DP production rate in the SN mantle, 
we use the classical-limit approximation 
of Ref.~\cite{Caputo:2025avc},
as the condition $T\gg\mu_e$ is satisfied
for $r\gtrsim R_c$ in the SFHo-18.8 model at $t_\mathrm{pb}=1$ s.
Thus,
the DP production rate per unit volume per unit energy 
in the mantle
is given by
\begin{equation}
\frac{dN^\mathrm{sC}}{dVdtd\omega}=
\frac{|(\epsilon_m)_T|^2 e^4}{16\pi^5}
T^2k e^{-\omega/T}\ln\left(
\frac{\omega T}{m_e^2}
\right).
\label{eq:semicompton:energy:spectrum:classical}
\end{equation}
Here, we adopt the classical-limit approximation instead of 
the degenerate-limit approximation of Ref.~\cite{Caputo:2025avc}, 
because the former agrees more closely with our exact calculation, 
as shown in the right panel of Fig.~\ref{fig:Comparison:SemiCompton:inthecoreandmantle}.

We also provide the exact calculation of 
the DP production rate from semi-Compton scattering 
in Appendix \ref{appendix:semicompton:fullcalculation}, 
where we compare the exact result
with different approximations adopted 
in the literature
\cite{Chang:2016ntp,Fiorillo:2025sln,Caputo:2025avc}. 
To facilitate our numerical calculation in our main 
analysis, we use 
Eqs.~\eqref{eq:semicompton:energy:spectrum} and \eqref{eq:semicompton:energy:spectrum:classical} for the DP production rates 
in the core and mantle, respectively, 
as they agree more closely with
the exact result 
than the other approximations in the literature, 
as shown in Fig.~\ref{fig:Comparison:SemiCompton:inthecoreandmantle} in Appendix \ref{appendix:semicompton:fullcalculation}.

\subsection{Comparison between different DP production channels}

In this section we compare DP production rates 
from different processes. To do so,
we compute the total DP production rate 
in the SN core via 
\begin{equation}
\frac{dN_a}{dt}=
4\pi 
\int_{m_{A'}}^\infty
d\omega
\int_0^{R_c}drr^2
\frac{dN_a}{dVdtd\omega}, 
\end{equation} 
where $R_c$ is the radius of the SN core. 
One can also obtain the total production rate
in the mantle by changing the integration limits 
from $(0,R_c)$ to $(R_c, R_\ast)$
for the integration on $r$, 
where $R_\ast$ is the radius of the progenitor star. 
In our analysis, we use $R_c=20$ km and $R_\ast=5\times10^{13}$ cm.

\begin{figure}
\centering
\includegraphics[width=0.49\linewidth]{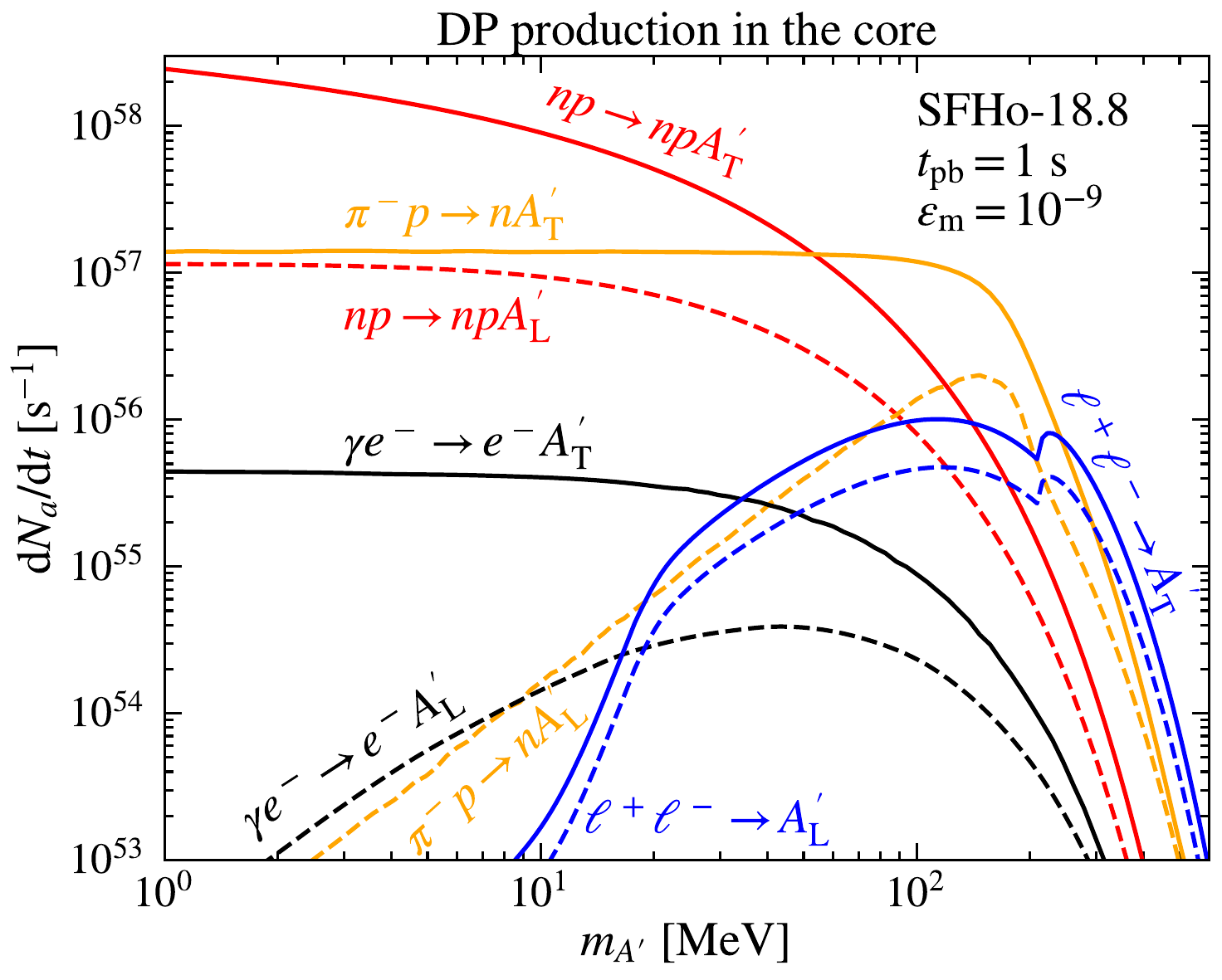}
\includegraphics[width=0.49\linewidth]{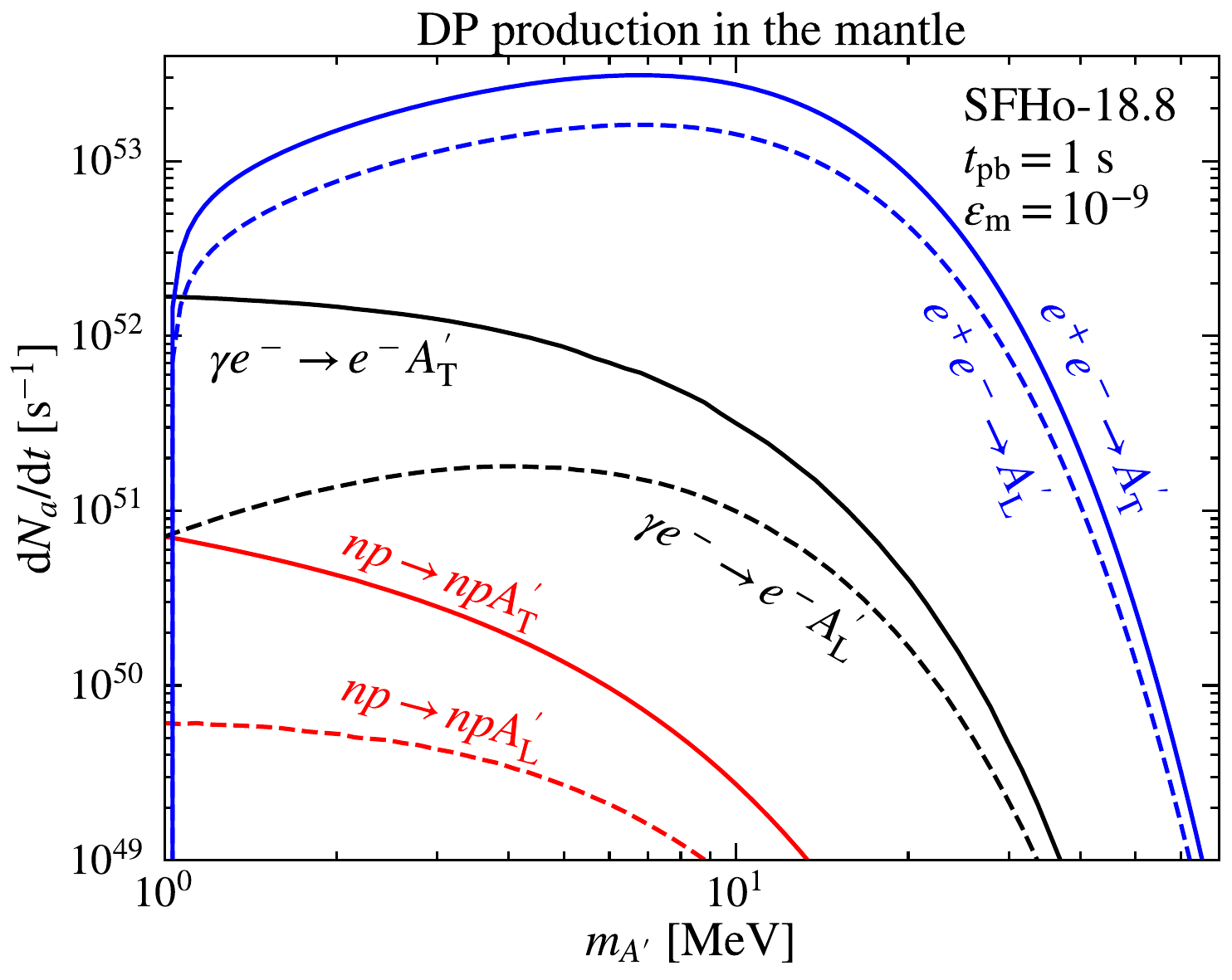}
\caption{Total 
DP production rates as a function of the DP mass 
for four different production channels in the SN core
({\bf left}) and in the mantle ({\bf right}): 
(1) lepton-antilepton coalescence 
$\ell^+\ell^-\rightarrow A'_{T,L}$ (blue), 
where we consider both electron and muon pairs in the initial state,  
(2) proton bremsstrahlung $np\rightarrow npA'_{T,L}$ 
(red),
(3) semi-Compton scattering 
$\gamma e^-\rightarrow e^-A'_{T,L}$ (black),
and
(4) pionic processes 
$\pi^-p\rightarrow nA'_{T,L}$ (orange). 
Here we use the SFHo-18.8 profiles at 1 second postbounce. 
Although $\epsilon_m$ depends on 
$m_{A'}$, $\omega$, and $r$, 
for simplicity we take $\epsilon_m = 10^{-9}$ in this figure.
We note that for small DP masses, 
$\epsilon_m$ exhibits a resonant enhancement when 
$m_{A'}^2\approx\mathrm{Re}\Pi_a$, 
whereas in the large-mass regime, 
$\epsilon_m\approx \epsilon$. 
The DP production rates from semi-Compton scattering
are based on the exact calculations 
discussed in Appendix 
\ref{appendix:semicompton:fullcalculation}. 
Here, we use solid (dashed) curves to denote 
transverse (longitudinal) DP production channels.}
\label{fig:productionrates}
\end{figure}

Fig. \ref{fig:productionrates} shows ${dN_a}/{dt}$,  
both for the SN core and for the SN mantle, 
from four different channels: 
(1) lepton-antilepton coalescence, 
(2) proton bremsstrahlung, 
(3) semi-Compton scattering, and 
(4) pionic processes. 
We present our calculation of the pionic contribution 
in Appendix~\ref{appendix:pionic:process}.

The left panel of Fig.~\ref{fig:productionrates}
shows the DP production rates within the SN core
at $t_\mathrm{pb}=1$ s with $\epsilon_m=10^{-9}$. 
Here for simplicity we have ignored the 
dependence on $m_{A'}$, $\omega$, $r$,
and taken a constant $\epsilon_m$ 
for the comparison in 
Fig.~\ref{fig:productionrates}. 
We find that 
the proton bremsstrahlung process dominates
for $m_{A'}\lesssim50$ MeV,
the lepton-antilepton coalescence processes
dominate for
$m_{A'}\gtrsim250$ MeV,
and the pionic processes dominate
in the intermediate mass range
$50\ \mathrm{MeV}\lesssim m_{A'}\lesssim 250$ MeV. 
We note that 
for $m_{A'}\gtrsim250$ MeV, 
the $e^+e^-$ and $\mu^+\mu^-$ contributions 
to lepton-antilepton coalescence are comparable.

The right panel of Fig.~\ref{fig:productionrates}
shows the DP production rates in the SN mantle 
at $t_\mathrm{pb}=1$ s
with 
$\epsilon_m=10^{-9}$. 
Unlike in the core,  
electron-positron coalescence 
dominates DP production in the mantle 
for $m_{A'}>2m_e$. 
We also find that, in the mantle, 
semi-Compton scattering  
dominates over proton bremsstrahlung, 
primarily due to the reduced proton 
and neutron number densities.

The semi-Compton processes are subdominant DP production channels 
in the SN core, even in the absence of pionic processes. 
However, the inverse semi-Compton process can dominate absorption far out in the star for 
$m_{A'}\leq1$ MeV \cite{Chang:2016ntp}. 
Thus, we include the semi-Compton process and its inverse process in our analysis.

We find that for all the four channels, 
both in the SN core and in the SN mantle, 
the production rates for the transverse modes 
dominate those for the longitudinal modes.

\section{Energy deposition in the mantle}
\label{sec:DP:ergdep}

To derive the LESN constraints on DPs, 
we compute the net energy
deposition in the SN mantle induced by DPs. 
Our treatment largely follows  
the formalism of Ref.~\cite{Huang:2025xvo}. 
See also Refs.~\cite{Fiorillo:2025yzf,Caputo:2025avc}.

DPs produced in the SN core propagate outward 
and may be reabsorbed in the surrounding mantle, 
thereby transferring energy from the core to
the mantle. Conversely, DPs produced in the mantle can either propagate 
back into the core or escape from the progenitor star, resulting in an
energy loss from the mantle. 
The net energy deposition in the mantle is
therefore given by \cite{Fiorillo:2025yzf,Caputo:2025avc,Huang:2025xvo}
\begin{equation}
E_d = E_c - E_m ,
\label{eq:energy-deposition-net}
\end{equation}
where $E_c$ denotes the energy transferred 
from the core to the mantle,
and $E_m$ accounts for the energy carried away 
by DPs produced in the mantle.
We compute $E_c$ and $E_m$ via 
\begin{align}
E_c &=
\sum_{a=T,L}\int dt 
\int_0^{R_c} dr
\int_{m_{A'}'(r)}^\infty 
d\omega
\frac{dL_a(r,\omega,t)}{drd\omega}
\mathcal H_a(r,\omega,t),
\label{eq:energy-deposition-core}
\\
E_m &=
\sum_{a=T,L}\int dt 
\int_{R_c}^{R_\ast} dr
\int_{m_{A'}'(r)}^\infty d\omega
\frac{dL_a(r,\omega,t)}{drd\omega}
\left[1-\mathcal H_a(r,\omega,t)\right],
\label{eq:energy-deposition-mantle}
\end{align}
where
$dL_a(r,\omega,t)/drd\omega$
is the luminosity
per unit radial distance
per unit energy,
$\mathcal H_a(r,\omega,t)$ denotes 
the probability of absorption in the mantle for 
a DP emitted at $(r,t)$ with energy $\omega$, 
$R_c=20$ km and $R_\ast=5\times10^8$ km are the core and progenitor radii
for the Garching group's muonic model SFHo-18.8
\cite{Caputo:2022mah}, 
and $m_{A'}'(r)=m_{A'}/\mathrm{lapse}(r)$
with $\mathrm{lapse}(r)$ being the gravitational lapse function
is 
the lower limit on the local DP energy.

The luminosity per unit 
radial distance per unit energy is computed via 
\cite{Huang:2025xvo} 
\begin{equation}
    \frac{d L_a\left(r, \omega, t\right)}{d r d \omega }= 4 \pi r^2 \, \mathrm{lapse}(r)^2 (1+2 v_r) 
    \omega \frac{dN_a}{dV dt d\omega}, 
    \label{eq:luminosity}
\end{equation}
where $dN_a/dVdtd\omega$ denotes the total DP production rate per unit volume per unit energy, 
and $v_r$ is the radial velocity of the medium,
such that the factor $(1+2v_r)$ accounts for the Doppler effects.  
Since $v_r \ll 1$ \cite{Caputo:2022mah}, 
we neglect $v_r$ throughout this work.

To obtain $\mathcal{H}_a(r,\omega,t)$, we first compute 
the averaged survival probability
$\langle e^{-\tau}\rangle=
(1/2)\int d\cos\theta\, 
e^{-\tau}$,
where 
$\theta$
is the polar angle of the DP momentum,
and $\tau$ is the DP optical depth. 
For a given DP trajectory characterized by the distance variable $s$,
the optical depth is computed via 
$\tau=\int ds\,\Gamma_\mathrm{damp}/v$, 
where
$\Gamma_\mathrm{damp}=\Gamma_{\rm abs}-\Gamma_e$
is the damping rate
with
$\Gamma_{\rm abs}$
($\Gamma_e$)
being the 
DP absorption (emission) rate,
and
$v$ is the DP velocity. 
See Ref.~\cite{Huang:2025xvo} for the detailed expressions for 
$\mathcal{H}_a(r,\omega,t)$. 
For a given DP polarization $a$,
the emission 
and absorption rates 
can be calculated from the
production rate per unit volume per unit energy via 
\cite{Weldon:1983jn,Li:2025beu}
\begin{equation}
\Gamma_e^a
= 
\frac{1}{g_a}
\frac{2\pi^2}{\omega k}
\frac{dN_a}{dV dt d\omega},
\quad
\Gamma_{\rm abs}^a
=
e^{\omega/T}
\Gamma_e^a,
\label{eq:absorption:rate}
\end{equation}
where $g_T=2$, $g_L=1$, 
and we have used the detailed balance relation.
See Appendix \ref{app:Absorption:and:emission:rates}
for the derivation of this relation. 
In our analysis, we use Eq.~\eqref{eq:absorption:rate} 
to compute the emission and absorption rates 
for the lepton-antilepton coalescence and semi-Compton processes. 
However, for the proton bremsstrahlung process, 
we use Eq.~(A.17) of Ref.~\cite{Chang:2016ntp} 
to obtain the inverse-bremsstrahlung absorption rate. 
This is because the proton bremsstrahlung analysis used 
the soft-radiation approximation which violates 
the detailed balance relation.

Note that each muon decays into a charged lepton and two neutrinos. 
The neutrinos escape the mantle freely and thus do not contribute to the explosion energy. 
Thus, for the $A'\to\mu^+\mu^-$ channel, 
we approximate the energy deposited in the mantle 
as one-third of the total DP energy, 
corresponding to the energy carried by the charged leptons.

\section{LESN and SN cooling constraints on DPs}
\label{sec:LESN:constraints}

To compute the LESN constraints on DPs, we use 
the Garching group's muonic model SFHo-18.8 
\cite{Bollig:2020xdr,CCSNarchive}, 
which provides profiles for 
temperature, 
chemical potentials, 
effective masses, 
mean field potential energies of nucleons, 
and the gravitational lapse factor. 
In our analysis, we use various profiles 
at the post-bounce time $t_\mathrm{pb}=1$ second and assume a time 
duration of 3 seconds for the SN explosion 
in Eqs.~(\ref{eq:energy-deposition-core}) and (\ref{eq:energy-deposition-mantle}).
The LESN constraints on DPs are obtained by 
requiring the net energy deposition in the 
mantle to satisfy $E_d \leq 0.1$ B,
where $1~\mathrm{B}=10^{51}~$erg.

\begin{figure}
    \centering
    \includegraphics[width=0.7\textwidth]{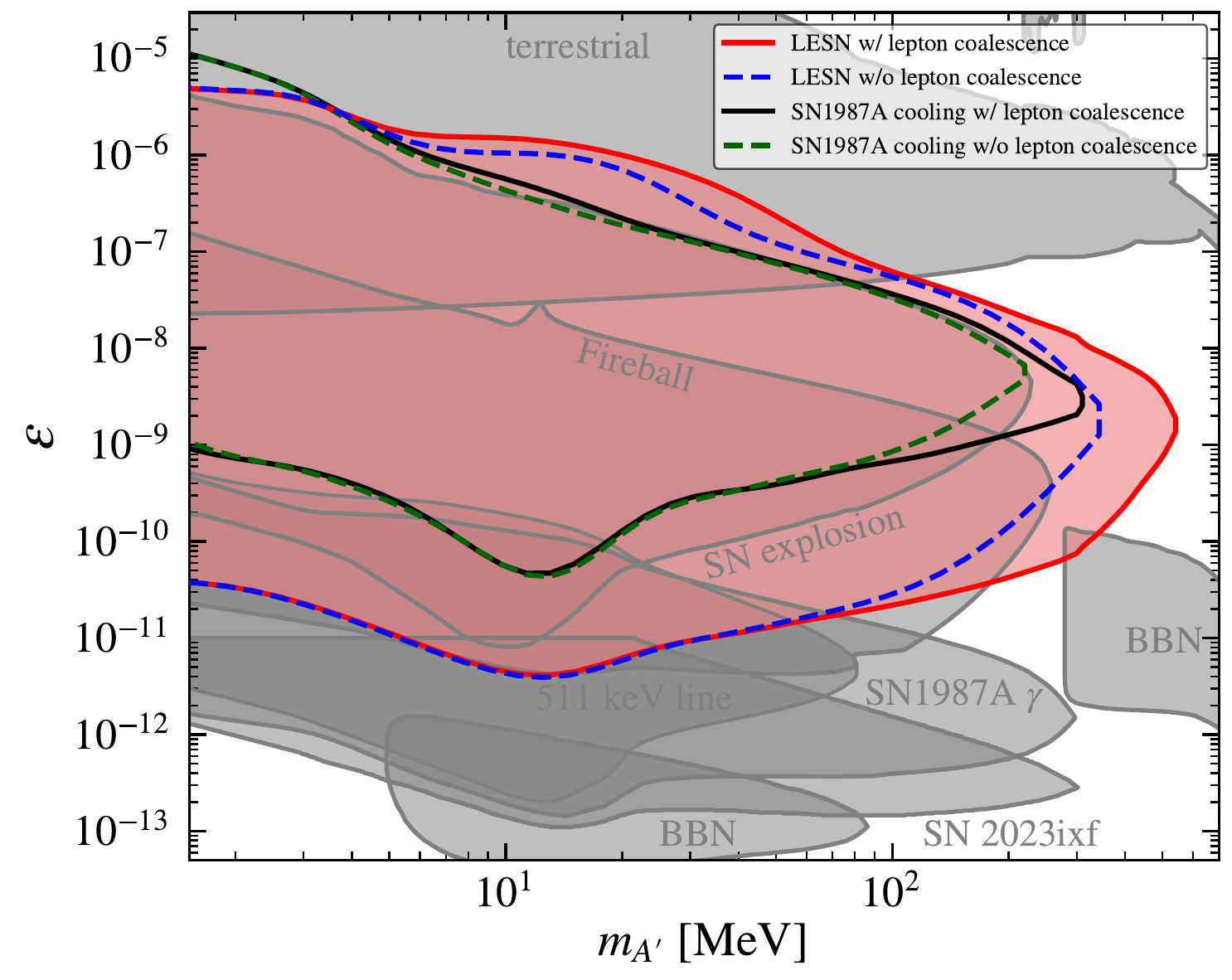}
\caption{LESN constraints and SN 1987A cooling constraints 
on DPs obtained using the SFHo-18.8 supernova model 
\cite{Bollig:2020xdr,CCSNarchive},  
with and without contributions from lepton-antilepton 
coalescence. 
The red solid curve shows
the LESN limit obtained by including 
$np\rightarrow npA'$, $e^+e^-\rightarrow A'$, 
$\mu^+\mu^-\rightarrow A'$,
and $\gamma e^-\rightarrow e^-A'$;
the blue dashed curve shows
the LESN limit obtained without 
the two lepton-antilepton coalescence processes; 
the DP absorption processes 
for these two curves
are $A'np\rightarrow np$, 
$A'\rightarrow e^+e^-$, 
$A'\rightarrow \mu^+\mu^-$,
and $A'e^-\rightarrow \gamma e^-$. 
The black solid (green dashed) curve shows the SN 1987A cooling constraints with (without) DP production
via $e^+e^-\rightarrow A'$
and $\mu^+\mu^-\rightarrow A'$, 
where we use the SFHo-18.8 supernova model
at $t_\mathrm{pb}=1$ s. 
For comparison, 
we also show the constraints from Ref.~\cite{Sung:2019xie} 
under the label ``SN explosion'',
which were derived by requiring the energy deposited by DPs 
in the SN mantle to be less than 1 B, 
considerably larger than the explosion energy 
of 0.1 B adopted in our LESN analysis. 
Ref.~\cite{Sung:2019xie} considered three DP production processes 
($pp\rightarrow ppA'$, $np\rightarrow npA'$, 
and $\gamma e^-\rightarrow e^-A'$) and 
one absorption process ($A'\rightarrow e^+e^-$). 
Also shown are other constraints,  
including those from 
terrestrial experiments 
\cite{Trener:DarkCast,Ilten:2018crw,Baruch:2022esd},
Big Bang nucleosynthesis (BBN),
the 511 keV gamma-ray line,
SN 1987A $\gamma$-ray emission 
(without the fireball mechanism),
and fireball formation in SNe and neutron stars;
for these constraints, we adopt the updated results 
presented in Ref.~\cite{Caputo:2025avc}. 
We also show the ``SN 2023ixf'' constraint
\cite{Cheng:2026ugs},
which probes DP energy deposition in the circumstellar medium. 
Note that previous LESN constraints derived in 
Refs.~\cite{Caputo:2025avc,Wang:2026zaq} are not shown here, 
as these analyses adopted either different SN models 
or different treatments of the production rates; 
see the main text and Appendix~\ref{sec:LS220} for more details.}
\label{fig:ConstraintsonDP}
\end{figure}

Fig.~\ref{fig:ConstraintsonDP} shows the LESN constraints  
on DPs, where the DP production processes include
$np\rightarrow npA'$, $e^+e^-\rightarrow A'$, 
$\mu^+\mu^-\rightarrow A'$,
and $\gamma e^-\rightarrow e^-A'$, 
and the DP absorption processes 
are the inverse processes of these production processes. 
Above the $2m_\pi$ threshold,
DPs can also decay via $A'\rightarrow\pi^+\pi^-$.
Although this decay channel is phase-space suppressed
near the threshold, its contribution becomes increasingly
important at higher DP masses \cite{Batell:2009yf,Fradette:2014sza,Buschmann:2015awa,Ilten:2018crw,Du:2019mlc,Coffey:2020oir,Caputo:2025avc}.
In our analysis, we neglect hadronic decay channels
and consider only the leptonic decay channels.
We find that LESNe probe previously unexplored parameter space 
for DP masses 
in the range of $\gtrsim 100$ MeV, surpassing both 
earlier SN explosion constraints 
\cite{Sung:2019xie} 
and existing terrestrial limits given in 
Refs.~\cite{Alexander:2016aln}. 
In particular, LESNe can probe DP masses up to
$\simeq 550$ MeV for $\epsilon \simeq 10^{-9}$.
Compared with earlier SN explosion constraints, 
LESN limits are stronger in both 
the high-mass and strong-coupling regimes. 
The improvement at high masses is 
primarily due to lepton-antilepton coalescence.  
As shown in Fig.~\ref{fig:ConstraintsonDP}, 
including lepton-antilepton coalescence 
extends the upper mass reach of the LESN exclusion region 
from 
$m_{A'}\simeq 350$ MeV to 
$m_{A'}\simeq 550$ MeV. 
This extension of the mass reach by about 200 MeV 
is partly
a consequence of the large electron chemical potential 
and the large temperature in the SN core, which allows 
electron-positron coalescence to reach sufficiently
high center-of-mass energies to produce heavy DPs.

In Fig.~\ref{fig:ConstraintsonDP}, 
we also update the SN 1987A cooling constraints 
by including the lepton-antilepton coalescence processes.
To do so, we require 
the luminosity of DPs escaping through the gain radius 
at $t_\mathrm{pb}=1$ s to satisfy 
$L_{A'}\leq3\times10^{52}$ erg/s. 
We compute the DP luminosity via \cite{Li:2025beu} 
\begin{align}
L_{A'}
=
\sum_{a=T,L}
\int_0^{R_g}
&dr
\int_{m_{A'}'(r)}^\infty
d\omega
\frac{dL_a(r,\omega,1~\mathrm{s})}{drd\omega}
\int_{-1}^1
\frac{d\mu}{2}
\nonumber\\
&\times
\exp\left[
-\int_0^{\sqrt{R_g^2-r^2(1-\mu^2)}-r\mu}
\frac{ds}{v}
\Gamma_\mathrm{damp}\left(\sqrt{r^2+s^2+2rs\mu},\omega,1~\mathrm{s}\right)
\right], 
\end{align}
where $R_g=21$ km
is the gain radius at $t_\mathrm{pb}=1$ s 
\cite{CCSNarchive}. 
Here we neglect the energy transfer from the mantle
back into the core via DPs.
Including this contribution would reduce the net energy loss
from the core, thereby weakening the cooling constraints
in the strong-coupling regime.
The black solid curve in Fig.~\ref{fig:ConstraintsonDP} 
shows the SN 1987A cooling constraints obtained 
by including DP production from lepton-antilepton coalescence, 
proton bremsstrahlung, 
and semi-Compton scattering;
the green dashed curve shows the constraints 
obtained without lepton-antilepton coalescence. 
We find that the inclusion of lepton-antilepton coalescence 
strengthens the SN 1987A cooling constraints,
extending the excluded region to higher DP masses. 
Note that Ref.~\cite{Sung:2021swd} also derived 
SN cooling constraints on DPs by including 
electron-positron coalescence, but not 
muon-antimuon coalescence. 
As shown in Fig.~\ref{fig:ConstraintsonDP}, 
the maximum DP mass excluded by SN cooling 
in our analysis is $\sim 300$ MeV. 
At this mass, the contribution of muon-antimuon 
coalescence to DP production is  
comparable to that of electron-positron coalescence.
We also note that the SN 1987A cooling constraints are weaker than the 
LESN constraints, as the latter impose a more stringent upper bound 
on the energy carried out of the SN core by DPs, 
nearly all of which decay within the mantle 
in the parameter region of interest.

Recently, Refs.~\cite{Caputo:2025avc,Wang:2026zaq} also 
derived LESN constraints on DPs.
Ref.~\cite{Caputo:2025avc} derived such limits by 
considering only proton bremsstrahlung and 
semi-Compton processes for DP production.
However, Ref.~\cite{Caputo:2025avc} adopted a different 
SN model, the LS220-s18.88 model, 
which features higher temperatures than the SFHo-18.8 model used 
in our main analysis. 
Since the LESN constraints depend on the SN model, 
we also perform our analysis using the LS220-s18.88 model 
in Appendix~\ref{sec:LS220}, 
allowing a direct comparison with Ref.~\cite{Caputo:2025avc} 
and an assessment of the impact of the $e^+e^-$ coalescence channel. 
As shown in Fig.~\ref{fig:LS220}, 
our LESN constraints are consistent with 
those of Ref.~\cite{Caputo:2025avc}, 
when only proton bremsstrahlung and semi-Compton processes are included. 
Including the electron coalescence process, $e^+e^-\to A'$, strengthens
the constraints at high masses, with this channel becoming
dominant for $m_{A'}\gtrsim \mathcal{O}(100)~{\rm MeV}$. 
Ref.~\cite{Wang:2026zaq} derived 
LESN constraints using the SFHo-18.8 profile, 
considering only proton bremsstrahlung 
for DP production.
Note that Ref.~\cite{Wang:2026zaq} adopted
the one-pion-exchange (OPE) potential, 
which can overestimate the proton bremsstrahlung rate 
in the SN core \cite{Rrapaj:2015wgs}. 
Despite this possible overestimate, 
our LESN exclusion region extends to higher DP masses, reaching 
$m_{A'}\simeq 550\,\mathrm{MeV}$, compared with
$m_{A'}\simeq 450\,\mathrm{MeV}$ in Ref.~\cite{Wang:2026zaq}.  
This extension is due to our inclusion of
lepton-antilepton coalescence ($\ell^+\ell^-\to A'$), which
dominates DP production at high masses.

\section{Summary}

In this work, we have derived new constraints on dark photons (DPs) 
from low-energy supernovae (LESNe) 
and updated the SN 1987A cooling constraints. 
In addition to proton bremsstrahlung and semi-Compton scattering,
which have been considered in previous LESN analyses,
we include lepton-antilepton coalescence (inverse decay),
$\ell^+\ell^-\to A'$ with $\ell=e,\mu$,
as DP production channels in the SN core. 
To our knowledge, this is the first study of 
muon-antimuon coalescence as a source of DPs in SN cores.
We find that lepton-antilepton coalescence plays an important role
in the production of high-mass DPs in SNe. 
Although the large electron chemical potential in the SN core 
suppresses the positron abundance, it also 
results in a large value of the average electron energy and thus
allows electron-positron coalescence to reach
sufficiently high center-of-mass energies to produce heavy DPs.
In the absence of pionic processes, 
electron-positron coalescence becomes the dominant
DP production channel for $m_{A'}\gtrsim\mathcal{O}(100)$ MeV.
For $m_{A'}\gtrsim250$ MeV,
the contributions from electron-positron coalescence
and muon-antimuon coalescence are comparable.

Using the SFHo-18.8 SN model and requiring
the net energy deposition in the SN mantle not to exceed 0.1 B,
we find that LESNe can probe previously unexplored
parameter space for DP masses above $\sim100$ MeV.
In particular, the inclusion of the two lepton-antilepton
coalescence channels extends the LESN mass reach
from $\simeq350$ MeV to $\simeq550$ MeV,
with the highest masses probed at $\epsilon\simeq10^{-9}$.
We also find that the inclusion of lepton-antilepton coalescence 
strengthens the SN 1987A cooling constraints, extending the excluded region to higher DP masses.
Note that the LESN constraints remain stronger than
the cooling constraints, primarily because
the explosion energies of LESNe are much smaller than
the energy released in neutrinos in SN~1987A.

We have also investigated the impact of thermal pions  
and found that their inclusion can further strengthen
the LESN constraints at intermediate masses.
However, given the substantial theoretical uncertainties
associated with the thermal pion abundance in the SN core,
we present these results separately from our main analysis.

Our findings suggest that lepton-antilepton coalescence
may also play an important role in other SN constraints on DPs,
including those derived from electromagnetic signatures
of DP decays outside the progenitor star.

\begin{acknowledgments}
We thank 
Yonglin Li, 
Chang Sub Shin, 
and Seokhoon Yun
for insightful discussions and correspondence. 
We especially thank Hans-Thomas Janka
for providing the SN profiles used for numerical calculations. 
The work is supported in part by the 
National Natural Science Foundation of China under Grant 
Nos.~12275128 and 12147103. 
The Feynman diagrams are created using the tikz-feynman package 
in \LaTeX\ \cite{Ellis:2016jkw}. 
\end{acknowledgments}

\appendix

\section{Absorption and emission rates}

\label{app:Absorption:and:emission:rates}

In this section, we describe our calculation of 
the DP absorption rate. We largely follow the analysis 
in Refs.~\cite{Weldon:1983jn,Chang:2016ntp,Li:2025beu}.  
In the SN frame, 
the absorption rate $\Gamma_{\rm abs}^a$ 
and the emission rate $\Gamma_e^a$  
for a DP with four-momentum $K^\mu=(\omega, {\bf k})$ 
and polarization $a$ are given by 
\cite{Weldon:1983jn}
\begin{align}
\Gamma^a_{\rm abs}(K)
&=
\frac{1}{2\omega}
\sum_{b,c}
\int d{\rm LIPS}_{bc}
\left|
\mathcal{M}(A',1,\dots,b\rightarrow 1',\dots,c')
\right|^2
f_1\cdots f_b
(1\pm f_1')\cdots(1\pm f_c'),
\label{eq:DP:absorptionrate}
\\
\Gamma^a_e(K) 
&=
\frac{1}{2\omega}
\sum_{b,c}
\int d{\rm LIPS}_{bc}
\left|
\mathcal{M}(1',\dots,c'\rightarrow A',1,\dots,b)
\right|^2
f_1'\cdots f_c'
(1\pm f_1)\cdots(1\pm f_b),
\label{eq:DP:productionrate}
\end{align}
where ${\cal M}$ is the matrix element, 
$\sum_{b,c}$ denotes the sum 
over the spin states of all particles except the DP $A'$, 
\begin{equation}
d{\rm LIPS}_{bc} \equiv 
d\Pi_1 \cdots d\Pi_b 
d\Pi_{1'} \cdots d\Pi_{c'}
(2\pi)^4\delta^{(4)}
(K+P_1+ \cdots +P_b-P'_1- \cdots -P'_c)
\end{equation}
is the Lorentz-invariant 
phase-space measure, and 
the plus and minus signs in the statistical factors
apply to bosons and fermions, respectively. 
Note that 
the absorption and emission rates can, in general, 
depend on the direction of the DP momentum 
in the SN frame. 
Also note that $\Gamma_{\rm abs}^a(K)$ and $\Gamma_e^a(K)$
are both intensive rates for a given DP mode, 
and their difference defines the damping rate 
(also known as the reduced absorption rate)
\cite{Hardy:2016kme}, 
$\Gamma_{\rm damp}^a(K)\equiv
\Gamma_{\rm abs}^a(K)-\Gamma_e^a(K)$; 
for a DP decay process,
$\Gamma_{\rm abs}^a(K)$ corresponds to the decay width in the medium.

For
bosons (fermions)
obeying
the Bose-Einstein
(Fermi-Dirac)
distribution
$f=[e^{(E-\mu)/T}\mp1]^{-1}$,
one has
$(1\pm f)/f=\exp[(E-\mu)/T]$ \cite{Weldon:1983jn}. 
Thus, one has  
\begin{equation}
\frac{f_1\cdots f_b(1\pm f_1')\cdots(1\pm f_c')}{f_1'\cdots f_c'(1\pm f_1)\cdots (1\pm f_b)}
=
e^{\omega/T}, 
\label{eq:ratio:statistics}
\end{equation}
where we have used  
energy conservation,  
$\omega = \sum_{j=1}^c E'_j-\sum_{i=1}^b E_i$, 
and the chemical equilibrium condition, 
$\sum_{j=1}^c\mu'_j = \sum_{i=1}^b\mu_i$.   
Note that the latter condition holds because, 
for each process involving a DP, 
there is a corresponding process involving a photon, 
which has a vanishing chemical potential. 
\footnote{Note that for a generic BSM process, 
$\Delta\mu \equiv \sum_{j=1}^c\mu_j'-\sum_{i=1}^b\mu_i$
need not vanish. If $\Delta\mu\neq 0$, 
the statistical-factor ratio is instead 
$\exp[(\omega-\Delta\mu)/T]$; see, e.g., Ref.~\cite{Li:2025beu}.}
Assuming CP invariance, which implies equal $|\mathcal{M}|^2$ 
for absorption and emission processes, 
one then finds the detailed balance relation, 
$\Gamma_\mathrm{abs}^a(K)=e^{\omega/T}\Gamma_e^a(K)$ 
\cite{Weldon:1983jn}.
Note that this relation does not require DPs 
to be in thermal equilibrium with the SN medium.

To relate these rates to the differential 
production rate, 
we first define the angle-averaged rate
(see also Ref.~\cite{Chang:2016ntp}) 
\begin{equation}
\Gamma (\omega) = \frac{1}{4\pi} 
\int d\Omega_{A'} \Gamma(K), 
\end{equation}
where $\Gamma$ denotes either the absorption or emission rate 
for a fixed polarization, and the average is taken over the 
DP propagation direction at fixed energy. 
The DP production rate per unit volume
for a given polarization $a$ is
\begin{equation}
\frac{dN_a}{dV dt}
=
\int
\frac{d^3k}{(2\pi)^3}
\Gamma_e^a(K)
=
\frac{1}{2\pi^2}
\int
d\omega\, \omega k
\Gamma_e^a(\omega), 
\end{equation}
which leads to 
\begin{equation}
\Gamma_e^a(\omega) 
= 
\frac{2\pi^2}{\omega k}
\frac{dN_a}{dV dt d\omega}.
\end{equation} 
For the two transverse modes $a=T=\pm$, 
we have 
\begin{equation}
\Gamma_e^T(\omega) 
= \frac{1}{g_T}
\frac{2\pi^2}{\omega k}
\frac{dN_T}{dV dt d\omega}, 
\end{equation}
where $g_T=2$.

To summarize, in our analysis, 
we first compute the differential production rate $dN_a/dVdtd\omega$, 
and then obtain the absorption rate via 
\begin{equation}
\Gamma_\mathrm{abs}^a(\omega)
=
e^{\omega/T}
\Gamma_e^a(\omega), 
\label{eq:abs:prod}
\end{equation}
where
\begin{equation}
\Gamma_e^a(\omega) = 
\frac{1}{g_a}
\frac{2\pi^2}{\omega k}
\frac{dN_a}{dVdtd\omega}. 
\label{eq:abs:prod:appA}
\end{equation}
Here $a=L,T$, and $g_a$ 
counts the polarization states included in $N_a$, 
with $g_L=1$ and $g_T=2$. 
Note that, for pionic processes, 
we compute the absorption rate via a different relation;
see Eq.~\eqref{eq:abs:pro:pion} for details. 
For the proton bremsstrahlung process,
we use Eq.~(A.17) of Ref.~\cite{Chang:2016ntp} 
to obtain the inverse-bremsstrahlung absorption rate, 
because the soft-radiation approximation used therein  
violates the detailed balance relation.
We then obtain the damping rate 
\begin{equation}
\Gamma_\mathrm{damp}^a(\omega)
=
\Gamma_\mathrm{abs}^a(\omega)-\Gamma_e^a(\omega),
\end{equation}
which enters both
the calculation of DP attenuation in the SN, 
and, through 
the imaginary part of the photon polarization function, 
the calculation of
the effective in-medium mixing parameter 
$(\epsilon_m)_a$ .

\section{Semi-Compton scattering}
\label{appendix:semicompton:fullcalculation}

In this section we provide a detailed analysis 
on the DP production rate 
from semi-Compton scattering
$e^- (P) + \gamma (Q) \to e^- (P') + A' (K)$. 
We also discuss the approximations given 
in Refs.~\cite{Chang:2016ntp,Fiorillo:2025sln,Caputo:2025avc}
for this process.

\subsection{Exact calculation}

For the semi-Compton scattering process 
$e^- (P) + \gamma (Q) \to e^- (P') + A' (K)$, 
the DP production rate
per unit volume
per unit energy 
is given by 
\cite{Fiorillo:2025sln,Li:2025beu,Huang:2025xvo} 
\begin{align}
\frac{dN_{ba}^\mathrm{sC}}{dVdtd\omega}=
\int_0^\infty& 
dp\frac{p^2}{E_p}
\int_0^{q_b^{\max}}
dq
\frac{q^2}{E_q}
\int_{-1}^1 dX
\int_0^{2\pi}d\phi
\Theta(1-|\cos\xi_b|)
\nonumber\\
&\times\frac{f_e(E_p)f_\gamma(E_q)[1-f_e(E_p+E_q-\omega)]}{512\pi^6|\textbf{p}+\textbf{q}|}
\sum_{\mathrm{spins}}\left|\mathcal{M}_{ba}^\mathrm{sC}\right|^2,
\label{eq:sC:energy:spectrum:originalform}
\end{align}
where
$a$ and $b$ represent the polarization mode of outgoing DP and incoming photon, respectively,
$f_\gamma(E_q)=[\exp(E_q/T)-1]^{-1}$
is the Bose-Einstein distribution for photons, 
$X\equiv\cos\theta$
with $\theta$
being the angle between $\textbf{p}$ and $\textbf{q}$, 
$\xi_b(\phi)$ is the DP polar (azimuthal) angle
with respect to
$\mathbf{p}+\mathbf{q}$,
and 
$q_b^{\rm max}$ denotes the maximum momentum for the incoming photon with polarization $b$.

The maximal momentum of the transverse photon
is $q_T^{\max}=\infty$. 
For the longitudinal photon, one has 
\cite{Braaten:1993jw}
\begin{equation}
\left(q_L^{\max}\right)^2
=
\frac{4\alpha}{\pi}
\int_0^\infty
dp
\frac{p^2}{E}
\left[
\frac{1}{v}\ln\left(
\frac{1+v}{1-v}
\right)
-1
\right]
\left[
f_{e^-}(E)+f_{e^+}(E)
\right],
\label{eq:MaximalLongitudinalMoment}
\end{equation}
where
$v=p/E$,
$E=\sqrt{p^2+m_e^2}$ and
$f_{e^\pm}(E)=\{\exp[(E\pm\mu_e)/T]+1\}^{-1}$
is the Fermi-Dirac distribution
for positrons and electrons,
respectively.
In a typical SN environment
where $T=30$ MeV, $\mu_e=200$ MeV,
and the in-medium electron mass
given by Eq.~(\ref{eq:Effectivemass})
is $m_e^R=11$ MeV,
we find that
$q_L^{\max}\approx33$ MeV.

The Heaviside function in 
Eq.~\eqref{eq:sC:energy:spectrum:originalform} 
imposes a constraint on $\cos\xi_b$:
\begin{equation}
\cos\xi_b =
\frac{pqX+\omega E_p+(\omega-E_p)E_q-(m_{A'}^2+Q_b^2)/2}{k|\textbf{p}+\textbf{q}|},
\end{equation}
leading to a constraint on $X_b$ 
(where the subscript $b$ denotes the polarization): 
\begin{equation}
    X_b^-\leq X_b\leq X_b^+,
\end{equation}
where
\begin{equation}
X_b^{\pm}\equiv
\frac{2(\omega-E_p)(\omega-E_q)+(Q_b^2-m_{A'}^2)\pm 2k\sqrt{(E_p+E_q-\omega)^2-m_e^2}}{2pq}.    
\end{equation}
Here $Q_b$ is
the momentum-dependent photon mass, 
which 
is solved from
the dispersion relation $Q_b^2=E_q^2-q^2=\mathrm{Re}\Pi_b$
with
\cite{Braaten:1993jw}
\footnote{For relativistic electrons
where $v\rightarrow1$,
Eqs.~(\ref{eq:PiT:generalform})
and (\ref{eq:PiL:generalform})
reduce to
Eqs.~(\ref{eq:transverse:polarization:function:B})
and (\ref{eq:longitudinal:polarization:function:B}).}
\begin{align}
&\mathrm{Re}\Pi_T=
\frac{4\alpha}{\pi}
\int_0^\infty
dp
\frac{p^2}{E}
\left[
\frac{E_q^2}{q^2}
-
\frac{E_q(E_q^2-q^2)}{2vq^3}
\ln\left(
\frac{E_q+vq}{E_q-vq}
\right)
\right]
\left[
f_{e^-}(E)
+
f_{e^+}(E)
\right],
\label{eq:PiT:generalform}
\\
&\mathrm{Re}\Pi_L
=\frac{4\alpha}{\pi}
\frac{E_q^2-q^2}{q^2}
\int_0^\infty
dp
\frac{p^2}{E}
\left[
\frac{E_q}{vq}
\ln\left(
\frac{E_q+vq}{E_q-vq}
\right)
-1-
\frac{E_q^2-q^2}{E_q^2-v^2q^2}
\right]
\left[
f_{e^-}(E)
+
f_{e^+}(E)
\right],
\label{eq:PiL:generalform}
\end{align}

The matrix element is
\begin{align}
\mathcal{M}_{ba}^\mathrm{sC}
=&
\frac{iP_{a\mu}^{\rho}}{K^2-\Pi_a}(i\epsilon m_{A'}^2) e^2
\epsilon_{a\rho}^\ast(K)
\sqrt{Z_b}\epsilon_{b\nu}(Q)
\bar{u}(P')
\nonumber\\
&\qquad\qquad
\times
\left(
\gamma^\mu
\frac{\slashed{P}+\slashed{Q}+m_e}{s-m_e^2}\gamma^\nu
+
\gamma^\nu
\frac{\slashed{P}-\slashed{K}+m_e}{u-m_e^2}
\gamma^\mu
\right)
u(P),
\end{align}
where the two 
photon wave-function renormalization factors
calculated from $Z_b=(1-\partial\mathrm{Re}\Pi_b/\partial\omega^2)^{-1}$
for on-shell relativistic photons are
\cite{Braaten:1993jw,Chu:2019rok}
\begin{align}
&Z_T
=
\frac{2E_q^2Q_T^2}{3\omega_p^2E_q^2-(Q_T^2)^2},
\\
&Z_L
=
\frac{2E_q^2}{3\omega_p^2-Q_L^2}.
\end{align}

Thus, the DP production rate
per unit volume
per unit energy in 
Eq.~(\ref{eq:sC:energy:spectrum:originalform}) 
can be rewritten as follows
\begin{align}
\frac{dN_{ba}^\mathrm{sC}}{dVdtd\omega}=
\int_0^\infty& 
dp\frac{p^2}{E_p}
\int_{E^{\min}}^{E_b^{\max}}
dE_q
\left|
\frac{\partial E_q}{\partial q}
\right|^{-1}
\frac{q^2}{E_q}
\int_{X_b^{-}}^{X_b^{+}} dX\Theta(1-|X|)
\int_0^{2\pi}d\phi \nonumber\\
&\times\frac{f_e(E_p)f_\gamma(E_q)[1-f_e(E_p+E_q-\omega)]}{512\pi^6|\textbf{p}+\textbf{q}|}
\sum_{\mathrm{spins}}\left|\mathcal{M}_{ba}^\mathrm{sC}\right|^2,
\label{eq:sC:energy:spectrum:2}
\end{align}
where $E^{\min}\equiv\max\{\omega+m_e-E_p,\omega_p\}$
and $E_b^{\max}=q_b^{\max}$.
In our analysis, we use 
Eq.~\eqref{eq:sC:energy:spectrum:2} 
for the exact evaluation of the DP production rate 
in the semi-Compton process.

\subsection{Approximated production rates}

Approximated DP production/absorption rates
from semi-Compton scattering
have been provided in previous studies
\cite{Chang:2016ntp,Caputo:2025avc}:
Ref.~\cite{Chang:2016ntp} provided a fitted formula
for DP absorption rate
when $\omega\lesssim200$ MeV
and $r\leq R_\nu$
with $R_\nu$ being the neutrinosphere radius; 
Ref.~\cite{Caputo:2025avc}
calculated the DP absorption rate
in the degenerate and classical limits
in the mantle region. 
In addition,
Ref.~\cite{Fiorillo:2025sln}
calculated the axion production
in the relativistic approximation 
for axions coupling to electrons. 
In our numerical analysis for 
DP production rates, we adopt 
the relativistic approximation given 
in Ref.~\cite{Fiorillo:2025sln}, 
because it agrees well with the exact analysis.
Below, we provide these approximated 
formulas for completeness:

\begin{itemize}

\item 

The fitted formula provided by 
Ref.~\cite{Chang:2016ntp} 
for the DP absorption rate
from semi-Compton scattering
for $\omega\lesssim200$ MeV and $r\leq R_\nu$
is given by 
\begin{equation}
\Gamma^\mathrm{sC}_a=\frac{8\pi\alpha^2|(\epsilon_m)_a|^2n_e}{3E_F(r)^2}\sqrt{\frac{\omega_p(r)}{\omega}}\times\left[
\frac{m_{A'}^2}{\omega^2}
\right]_{a=L},
\label{eq:semicompton:essig}
\end{equation}
where
$n_e$ is the electron number density,
$E_F=\sqrt{m_e^2+(3\pi^2n_e)^{2/3}}$
is the Fermi energy,
and $\omega_p=\sqrt{4\pi\alpha n_e/E_F}$ 
is the plasma frequency.

\item 

For the DP absorption outside the SN core,
Ref.~\cite{Caputo:2025avc} considers two regimes:
degenerate electrons ($\mu_e\gg T$)
at the outer boundary of the SN core ($r\gtrsim20$ km)
and classical electrons ($T\gg \mu_e$) in the gain region:
\begin{align}
&\Gamma^\mathrm{sC}
=
\frac{|(\epsilon_m)_T|^2\alpha^2\mu_e^2}{2\pi\omega}
\ln\left(
\frac{\omega\mu_e}{m_e^2}
\right)
\quad
(\mu_e\gg T),
\label{eq:semicompton:degenerate}
\\
&\Gamma^\mathrm{sC}
=
\frac{|(\epsilon_m)_T|^2\alpha^2T^2}{\pi\omega}
\ln\left(
\frac{\omega T}{m_e^2}
\right)
\quad
(T \gg \mu_e).
\label{eq:semicompton:classical}
\end{align}
Note that Ref.~\cite{Caputo:2025avc} 
used the complete, fully numerical production 
and absorption rates in their final results.

\item 

Ref.~\cite{Fiorillo:2025sln}
calculates the axion production
in the relativistic approximation
for axions coupling to electrons.
We follow Ref.~\cite{Fiorillo:2025sln} to compute
the DP production rate using the relativistic approximations; 
the result is given by Eq.~(\ref{eq:semicompton:energy:spectrum}). 

\end{itemize}

To obtain the DP production rate 
per unit volume per unit energy
from the DP absorption rate, we use 
\cite{Li:2025beu}
\begin{equation}
\frac{dN_a^\mathrm{sC}}{dVdtd\omega}
=
\frac{g_a}{2\pi^2}k\omega e^{-\omega/T}\Gamma_a^\mathrm{sC}.
\label{eq:productionrate:inthemantle}
\end{equation}

Below we compare these approximate rates
both in the SN core and in the SN mantle
with the exact calculation, 
Eq.~\eqref{eq:sC:energy:spectrum:2}. 
To do so, we compute the total DP production 
rate in the SN core via  
\begin{equation}
\frac{dN_a}{dt} =  
4\pi \int_0^{R_c} dr r^2 \int_{m_{A'}}^{\infty}
d\omega \frac{dN_a}{ dVdtd\omega}.  
\label{eq:productionrates:inthecore}
\end{equation}
The total production rate in the SN mantle can 
be obtained by modifying the integration limits on $r$ 
from $(0, R_c)$ to $(R_c, R_\ast)$ 
in Eq.~(\ref{eq:productionrates:inthecore}).

\begin{figure}
    \centering
    \includegraphics[width=0.49\linewidth]{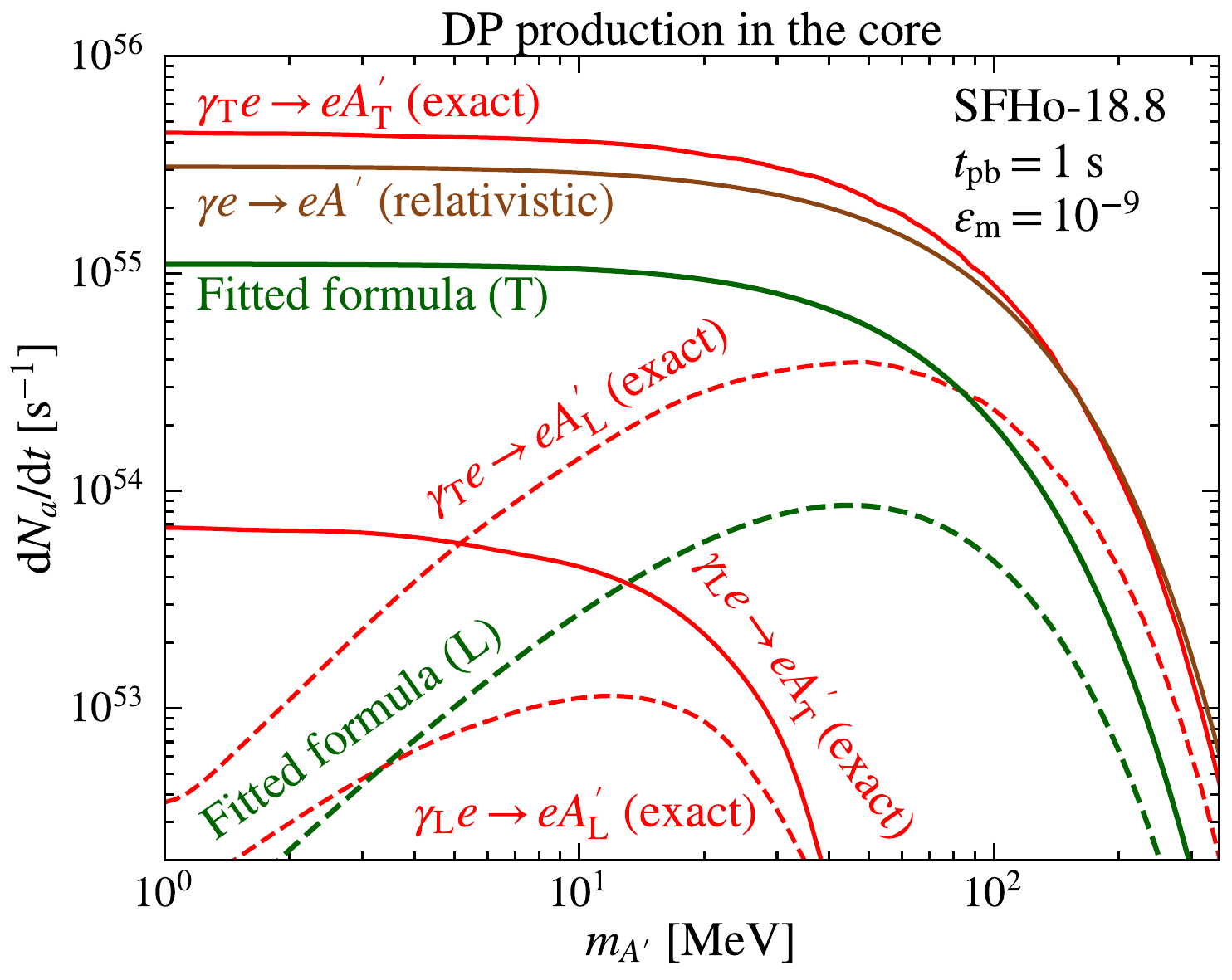}
    \includegraphics[width=0.49\linewidth]{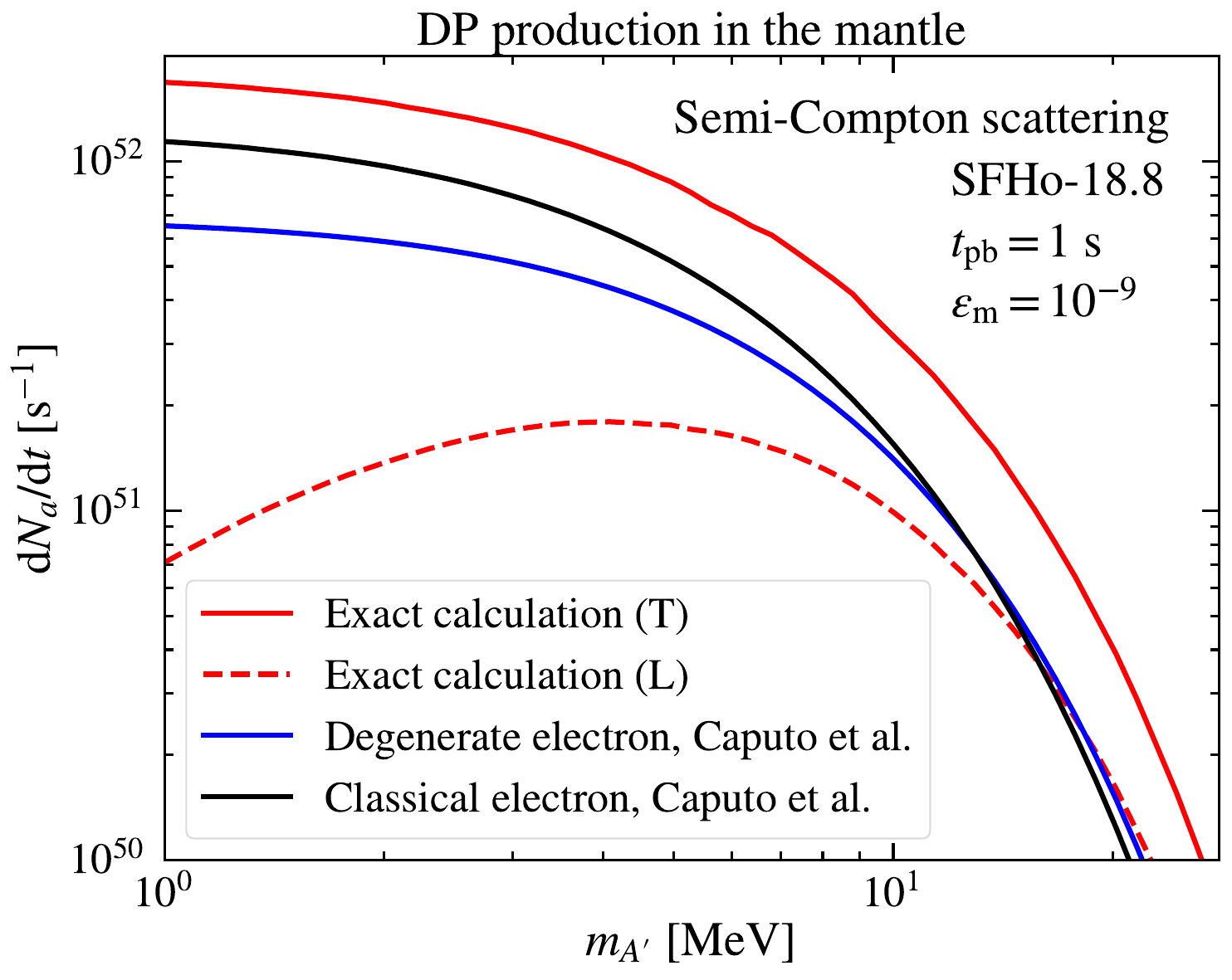}
    \caption{\textbf{Left panel:}
    DP production rates
    from semi-Compton scattering
    in the SN core,
    where
     the brown curve is calculated from Eq.~(\ref{eq:semicompton:energy:spectrum})
     (the relativistic approximation used in Ref.~\cite{Fiorillo:2025sln}),
     the red curves are the exact calculations
     derived from Eq.~(\ref{eq:sC:energy:spectrum:2}),
     and
     the green curves are calculated from Eq.~(\ref{eq:semicompton:essig})
     (the fitted formula provided in Ref.~\cite{Chang:2016ntp}). 
     \textbf{Right panel:}
     DP production rates
     from semi-Compton scattering
     in the mantle,
     where the red curves are the exact calculations
     derived from Eq.~(\ref{eq:sC:energy:spectrum:2}),
     the blue and black curves
     are calculated 
     by assuming degenerate
and classical electrons
using Eqs.~(\ref{eq:semicompton:degenerate})
and (\ref{eq:semicompton:classical}),
which are suggested in Ref.~\cite{Caputo:2025avc}. 
In both panels,
the solid (dashed) curves correspond to transverse (longitudinal) DP production rates.
We use the SFHo-18.8 profiles at $t_\mathrm{pb}=1$ s with fixed couplings $\epsilon_m=10^{-9}$.
}
     
    \label{fig:Comparison:SemiCompton:inthecoreandmantle}
\end{figure}

The left panel of
Fig.~\ref{fig:Comparison:SemiCompton:inthecoreandmantle} 
shows the total DP production rate in the SN core. 
The total rate computed via 
the relativistic approximation
\cite{Fiorillo:2025sln}, 
Eq.~\eqref{eq:semicompton:energy:spectrum}, 
agrees well with the exact calculation 
for $m_{A'}\gtrsim100$ MeV, 
but underestimates the rate by about 30\%
for $m_{A'}\lesssim100$ MeV. 
The total rate in the core 
computed via the fitted formula
\cite{Chang:2016ntp},  
Eq.~(\ref{eq:semicompton:essig}), 
is found to 
be smaller than the exact result by about a factor of 4, 
for both the transverse and longitudinal modes.

The right panel of
Fig.~\ref{fig:Comparison:SemiCompton:inthecoreandmantle} 
shows the total DP production rate in the SN mantle. 
We compute the total rates 
both by using the exact analysis for the two 
polarization modes and by using two approximations:
the degenerate limit in Ref.~\cite{Caputo:2025avc}, 
Eq.~(\ref{eq:semicompton:degenerate}), 
and the classical limit in Ref.~\cite{Caputo:2025avc}, 
Eq.~(\ref{eq:semicompton:classical}). 
We find that both the classical limit and 
the degenerate limit 
underestimate the total production 
in the SN mantle by a factor of a few, 
and the former agrees better 
with the exact analysis.

To facilitate the 
numerical analysis presented in Fig.~\ref{fig:ConstraintsonDP}, 
we compute the DP production rate from semi-Compton using 
the relativistic approximation
of Ref.~\cite{Fiorillo:2025sln} in the SN core,
and the classical-limit approximation of Ref.~\cite{Caputo:2025avc} 
in the SN mantle, 
since both agree more closely with our exact calculations 
than the other approximations considered.

\section{DP production through pionic processes}
\label{appendix:pionic:process}

In hot and dense matter, 
thermal pions can become abundant \cite{Fore:2019wib}, 
and may significantly affect the production of new particles in SNe,
including axions  
\cite{Carenza:2020cis} 
(see also 
\cite{Fischer:2021jfm,Choi:2021ign,Lella:2022uwi,Lella:2023bfb,Carenza:2023lci,Cavan-Piton:2024ayu,Lella:2024dmx,Lella:2024hfk,Manzari:2024jns,Arias-Aragon:2024gdz,Alonso-Gonzalez:2024ems,Carenza:2025uib,Candon:2025fnb}), 
and dark gauge bosons \cite{Shin:2022ulh}. 
Thus, we consider here DP production through
processes with pions in the initial state. 
We largely follow the treatment in Ref.~\cite{Shin:2022ulh}; 
the main difference is that we adopt a smaller pion chemical potential, 
which reduces the $\pi^-$ abundance and hence the DP production rate.

\begin{figure}
    \centering
    \includegraphics[width=0.32 \textwidth]{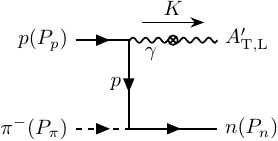}
    \includegraphics[width=0.32 \textwidth]{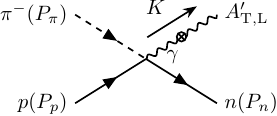}
    \includegraphics[width=0.32 \textwidth]{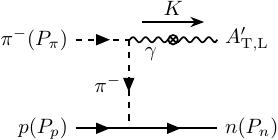}
    \caption{DP production via pionic processes: 
    $\pi^-(P_\pi)+p(P_p)\rightarrow n(P_n)+A'(K)$
    \cite{Shin:2022ulh}. 
    }
    \label{fig:pionicprocess:feynmandiagram}
    \label{fig:diagram:pion}
\end{figure}

The leading pionic process for DP production
is $\pi^-(P_\pi) + p(P_p) \to n(P_n) + A'(K)$, with 
the corresponding Feynman diagrams shown in 
Fig.~\ref{fig:diagram:pion}. 
Note that, in the Boltzmann approximation, 
the $\pi^+$ abundance is suppressed 
relative to the $\pi^-$ abundance by a factor of 
$\sim e^{-2\mu_\pi/T}$, 
where $\mu_\pi$ is the $\pi^-$ chemical potential; 
this corresponds
to a suppression factor of 
$\sim 10^{-3}$ 
for $\mu_\pi \simeq 100$ MeV and $T\simeq 30$ MeV.
We also note that although thermal pions may be abundant in SN cores, 
there is significant uncertainty associated with 
their actual abundance 
\cite{Fiorillo:2025gnd,Candon:2025sdm}. 
While a virial-expansion study found that
the $\pi^-$ abundance could be comparable to
that of muons \cite{Fore:2019wib}, 
a later study using chiral perturbation theory 
found that the in-medium $\pi^-$ mass
increases with density \cite{Fore:2023gwv}, 
potentially suppressing its abundance 
\cite{Fiorillo:2025gnd}.

For DP production via pionic processes, we  
adopt the production rate given in
Ref.~\cite{Shin:2022ulh}, which used chiral perturbation theory 
to derive a low-energy effective Lagrangian describing the interactions among 
pions, nucleons and photons. 
Starting from this Lagrangian, 
the interactions of DPs with pions and nucleons can be obtained 
by replacing the photon field 
with the dark photon field $A'$ 
and using the 
effective DP–SM couplings 
given in Eq.~\eqref{eq:effective:L}, 
thereby incorporating the effects of 
in-medium photon–DP mixing. 
This then leads to the diagrams 
in Fig.~\ref{fig:diagram:pion}.

The DP production rates  
for the transverse and longitudinal modes are given by 
\cite{Shin:2022ulh} 
\begin{equation}
\frac{dN_a^\pi}{dVdtd\omega}
=\frac{|(\epsilon_m)_a|^2 e^2g_A^2\sqrt{(m_N^\ast)^3T^7}}{2\sqrt{2}\pi^5f_\pi^2 
\left|{\partial E_\pi}/{\partial{p}_\pi}\right|
}
\left[
\frac{m_{A'}}{\kappa_\pi T}
\right]^j
\frac{z_pz_\pi x_\pi^2}{e^{\kappa_\pi-y_\pi}} \textbf{m}_a^2
\int dx_p\frac{x_p^2}{e^{x_p^2}+z_p}\frac{e^{x_p^2}}{e^{x_p^2}+z_n},
\label{eq:pion:production:main}
\end{equation} 
where $E_\pi$ ($m_\pi$) is the energy ({vacuum} mass) of the pion, $p_\pi \equiv |{\bf p}_\pi|$ 
is the magnitude of the pion three-momentum, 
$m_N^*$ is the Landau effective mass of {the} nucleon, $j=0 (2)$ for $a=T(L)$, 
$f_\pi\simeq93$ MeV is the pion decay constant,
$g_A=1.27$ is the axial-vector coupling constant,
$z_i=\exp[(\mu_i-m_i)/T]$
is the fugacity of a particle $i$ 
with chemical potential $\mu_i$ and vacuum mass $m_i$, 
$x_p=p_p/\sqrt{2m_N^\ast T}$,
$x_\pi=p_\pi/T$,
$\kappa_\pi=\omega/T$, and 
$y_\pi=m_\pi/T$. 
The $\textbf{m}_a^2$ term in 
Eq.~\eqref{eq:pion:production:main} 
{is} given by
\begin{align}
\textbf{m}_T^2=&
1+\frac{\tilde{y}_\pi^2}{\tilde{\kappa}_\pi^2}\left[
\frac{\tilde{\kappa}_\pi^2}{2\kappa_\pi^2}
+
\frac{y_\pi^2\tilde{\kappa}_\pi^2}{2(\tilde{\kappa}_\pi^4-x_\pi^2\kappa_\pi^2)}
-
\frac{\mathrm{arctanh}(x_\pi\kappa_\pi/\tilde{\kappa}_\pi^2)}{x_\pi\kappa_\pi/\tilde{\kappa}_\pi^2}
\right],
\\
   \textbf{m}_L^2=&
\left(1+\frac{\tilde{y}_\pi^2}{\tilde{\kappa}_\pi^2}\right)\frac{\mathrm{arctanh}(x_\pi\kappa_\pi/\tilde{\kappa}_\pi^2)}{x_\pi\kappa_\pi/\tilde{\kappa}_\pi^2}-\frac{1}{2}\left(
1+\frac{\tilde{y}_\pi^2}{\kappa_\pi^2}
+
\frac{y_\pi^2\kappa_\pi^2}{\tilde{\kappa}_\pi^4-x_\pi^2\kappa_\pi^2}
\right), 
\end{align}
where $\tilde{y}_\pi^2=P_\pi^2/T^2$, 
$\tilde{\kappa}_\pi=\tilde{\omega}/T$ with 
$\tilde{\omega}=\sqrt{(E_\pi^2+{\bf p}_\pi^2+m_\pi^2)/2}$. 
Note that 
the chemical potential of $\pi^-$ is determined via 
$\mu_\pi=\mu_n-\mu_p$. 
Also note that in general one has  
$P_\pi^2 \neq m^2_\pi$ due to the 
significant pion self-energy in the plasma.

The DP absorption rate in pionic processes 
could be computed in terms of the production rate 
via Eq.~\eqref{eq:abs:prod}, 
which is derived through 
$\Gamma_{\rm abs} (\omega) = e^{\omega/T} \Gamma_e (\omega)$ 
by using the Fermi-Dirac (Bose-Einstein) distribution  
for fermions (bosons). 
However, 
in our analysis, we adopt the pion distribution given in  
Ref.~\cite{Fore:2019wib}, 
where it is provided only in the Boltzmann approximation. 
Thus, below we re-derive the relation between 
the DP absorption and production rates  
by using the Boltzmann distribution for pions 
and Fermi-Dirac/Bose-Einstein distributions for 
all other particles. 
According to Eqs.~(\ref{eq:DP:absorptionrate})
and (\ref{eq:DP:productionrate}),
the DP absorption
and emission rates
from the pionic process
$A'(K)+n(P_n)\leftrightarrow \pi^-(P_\pi)+p(P_p)$
for polarization $a$
are
\begin{align}
\Gamma_{\rm abs}^a (K)
&=
\frac{1}{2\omega}
\int 
d\mathrm{LIPS}_{np\pi}
\sum_\mathrm{spins\neq A'}
\left|
\mathcal{M}_a(A'+n\rightarrow p+\pi^-)
\right|^2
f_n(1-f_p)(1+f_{\pi^-}),
\\
\Gamma_e^a (K)
&=
\frac{1}{2\omega}
\int 
d\mathrm{LIPS}_{np\pi}
\sum_\mathrm{spins \neq A'}
\left|
\mathcal{M}_a(\pi^-+p\rightarrow n+A')
\right|^2
f_{\pi^-}f_p(1-f_n).
\end{align}
Using the Boltzmann distribution
$f_{\pi^-}= e^{-(E_\pi-\mu_\pi)/T}$
for pions, 
one has 
\begin{equation}
\frac{f_n(1-f_p)(1+f_{\pi^-})}{f_{\pi^-}f_p(1-f_n)}
=
e^{\omega/T}+e^{(E_p-E_n)/T}e^{\mu_\pi/T} 
\simeq 
e^{\omega/T}+e^{\mu_\pi/T}, 
\end{equation}
where $E_p$ and $E_n$ are the proton and neutron energies,
respectively, and
we have used $E_p \simeq E_n$. 
Thus, the absorption rate in the pionic processes 
is computed via 
\begin{equation}    
\Gamma^\mathrm{abs}_a=
\left(
e^{\omega/T}+e^{\mu_\pi/T}
\right)
\frac{2\pi^2}{g_ak\omega}\frac{dN_a^\pi}{dVdtd\omega}.
\label{eq:abs:pro:pion}
\end{equation}

\begin{figure}
    \centering
    \includegraphics[width=0.55\textwidth]{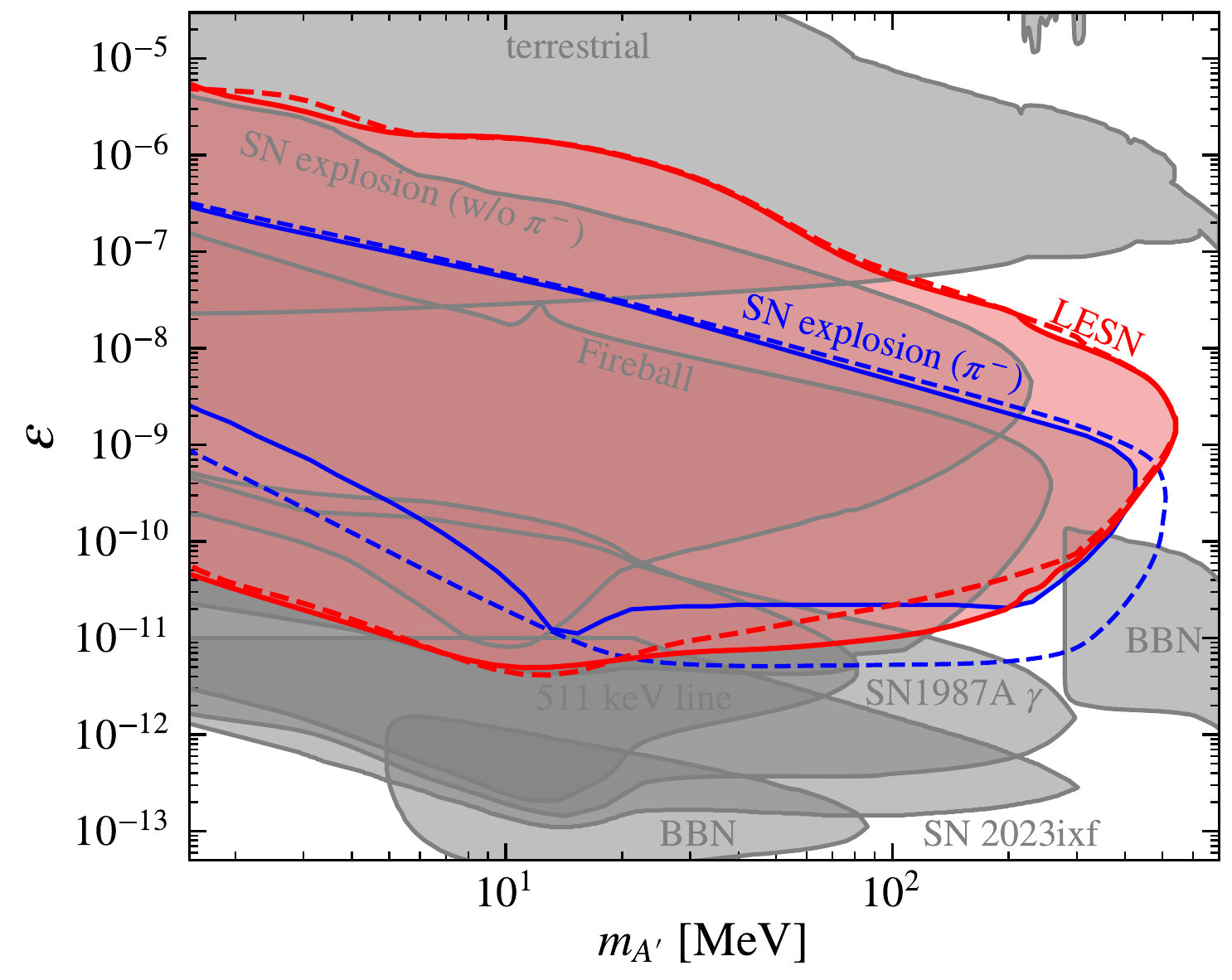}
    \caption{Same as Fig.~\ref{fig:ConstraintsonDP},  
    except for the following two differences: 
    (1) 
    The LESN constraints (red shaded region) 
    for an explosion energy of 0.1 B 
    are obtained by 
    additionally including DP production 
    via the pionic process $\pi^-p\rightarrow nA'$
    and DP absorption via its inverse process.
    Here, we use the modified profiles
    for the SFHo-18.8 model; see main text for details. 
     The red dashed curve is taken from Fig.~\ref{fig:ConstraintsonDP}, 
     where the pionic process is not considered.
     (2)  
    The SN constraints (blue solid curve) 
    for an explosion energy of 1 B 
    are obtained by considering DP production only via 
    the pionic process and DP absorption only via  
    the decay $(A'\to e^+e^-)$. 
    Here, we use the same one-zone model 
    as in Ref.~\cite{Shin:2022ulh}: 
    $T=30~$MeV,
    $\rho=2.6\times10^{14}~\mathrm{g}\,\mathrm{cm}^{-3}$,
    and
    $Y_p=0.3$. 
    This follows the same treatment as that in Ref.~\cite{Shin:2022ulh}. 
    The blue dashed curve is taken from Ref.~\cite{Shin:2022ulh}. 
    The difference between the blue solid and blue dashed curves 
    arises primarily from the different values adopted for the pion chemical potential: 
    we use $\mu_\pi = 116$ MeV, 
    whereas Ref.~\cite{Shin:2022ulh} used 
    $\mu_\pi=200$ MeV.}  
\label{fig:ConstraintsonDP:withpion}
\end{figure}

To evaluate these rates, we need the pion energy
$E_\pi(p_\pi)$ entering Eq.~\eqref{eq:pion:production:main}.
In the SN core, interactions with other particles
significantly modify the pion energy \cite{Fore:2019wib}:
\begin{equation}
E_\pi (p_\pi)  
=\sqrt{p_\pi^2+m_\pi^2}+\Sigma_{\pi^-}(p_\pi),
\label{eq:on:shell:condition:pion}
\end{equation}
where $\Sigma_{\pi^-}(p_\pi)$ 
is the real part of the momentum-dependent pion self-energy. 
We follow Ref.~\cite{Fore:2019wib} by computing  
the pion self-energy via 
\begin{equation}
    \Sigma_{\pi^-}=\int\frac{d^3p_N}{(2\pi)^3}
    \sum_{N=n,p}f_N
    V_{N\pi^-}^{(ps)}(p_{\rm cm}),
    \label{eq:pion:self:energy}
\end{equation}
where $V_{N\pi^-}^{(ps)}$ describes the pion-nucleon interaction and
$f_N$ is the Fermi-Dirac distribution for nucleons, 
which is given by \cite{Fore:2019wib,Carenza:2019pxu}
\begin{equation}
    f_N=\left\{{\rm exp}\left[\left(m_N+\frac{p_N^2}{2m_N^*}+U_N-\mu_N\right)/T\right]+1\right\}^{-1},
\label{eq:nucleon:distribution}
\end{equation}
where $p_N \equiv |{\bf p}_N|$ is the magnitude of the nucleon three-momentum, $m_N$ is the vacuum nucleon mass, 
$U_N$ is the mean field potential energy, and $\mu_N$ is the chemical potential. 
For the SFHo-18.8 calculation, 
shown in Fig.~\ref{fig:ConstraintsonDP:withpion}, 
the background values of
$m_N^*$, $U_N$ and $\mu_N$ are taken from the profiles
at $t_{\rm pb}=1$ s \cite{Bollig:2020xdr,CCSNarchive}.
The modification of the particle number densities
is described below.
The pion-nucleon interaction term is computed via 
\cite{Fore:2019wib} 
\begin{equation}
    V_{N\pi^-}^{(ps)}(p_{\rm cm})=-\alpha_\pi\sum_{I,l,\nu}(2l+1)\frac{2\pi\delta_{l,\nu}^I}{\tilde{m}p_{\rm cm}},
\end{equation}
where $\tilde{m}=m_\pi m_N/(m_N+m_\pi)$,  
$\delta_{l,\nu}^I$ are the phase shifts,  
$I$ is the isospin, 
$l$ is the angular momentum, 
and 
$\nu=\pm$ is the nucleon spin-projection. 
In our analysis, we use $\alpha_\pi=0.139$, corresponding to $T = 30$ MeV
and
$n_B=n_0$
\cite{Fore:2019wib}.
Here, $n_B=n_n+n_p$ is the baryon number density,
$n_n$ and $n_p$ are the neutron and proton number densities,
and $n_0=0.16~\mathrm{fm}^{-3}$ is the nuclear saturation density.
We use the six states in Fig.~(1) of Ref.~\cite{Fore:2019wib} 
for the pion-nucleon phase shifts $\delta_{l,\nu}^I$.
The center of mass momentum $p_{\rm cm}$ is
\begin{equation}
p_{\rm cm}=\tilde{m}\sqrt{\frac{p_\pi^2}{m_\pi^2}+\frac{p_N^2}{m_N^2}-\frac{2p_\pi p_N}{m_\pi m_N}\cos\theta},
\end{equation}
where $\theta$ is the relative angle between ${\bf p}_\pi$ and ${\bf p}_N$.

Next, we follow Ref.~\cite{Fore:2019wib} to compute 
the mean field potential energy $U_N$ 
and the Landau effective mass $m_N^\ast$ for nucleons. 
To do so, we first compute the  
nucleon contribution to the energy density 
\cite{Fore:2019wib,Fore:2021lui}:
\begin{align}
    \mathcal{E}(n_n,n_p,T)&=\frac{\tau_n}{2m_n}+\frac{\tau_p}{2m_p}+n_B(\tau_n+\tau_p)\left[\frac{t_1}{4}\left(1+\frac{x_1}{2}\right)+\frac{t_2}{4}\left(1+\frac{x_2}{2}\right)\right]\nonumber\\
    &+(\tau_nn_n+\tau_pn_p)\left[\frac{t_2}{4}\left(\frac{1}{2}+x_2\right)-\frac{t_1}{4}\left(\frac{1}{2}+x_1\right)\right]\nonumber\\
    &+\frac{t_0}{2}\left[\left(1+\frac{x_0}{2}\right)n_B^2-\left(\frac{1}{2}+x_0\right)(n_n^2+n_p^2)\right]\nonumber\\
    &+\frac{t_3}{12}\left[\left(1+\frac{x_3}{2}\right)n_B^2-\left(\frac{1}{2}+x_3\right)(n_n^2+n_p^2)\right]n_B^{\epsilon_0},
    \label{eq:energy:density:1}
\end{align}
where $t_0$, $t_1$, $t_2$, $t_3$, $x_0$, $x_1$, $x_2$, $x_3$, 
and $\epsilon_0$ are the Skyrme parameters \cite{Fore:2019wib}. 
We use $x_0=0.16154$, $x_1=-0.047986$, $x_2=0.027170$, $x_3=0.13611$, 
$\epsilon_0=0.14416$, $t_0=-2719.7\; {\rm MeV\;fm^{3}}$, 
$t_1=417.64\; {\rm MeV\;fm^{5}}$, $t_2=-66.687\; {\rm MeV\;fm^{5}}$, 
and $t_3=15042\; {\rm MeV\;fm^{3+3\epsilon_0}}$ \cite{Steiner:2004fi}.
Here, $\tau_n$ and $\tau_p$ are given by 
\begin{equation}
    \tau_{N}=\frac{g_N}{(2\pi)^3}\int f_{N}(p)p^2d^3p,
\end{equation}
where $f_N(p)$ is given by 
Eq.~\eqref{eq:nucleon:distribution}, and $g_N=2$. 
To proceed,  
we take the functional derivative of $\mathcal{E}(n_n,n_p,T)$ 
with respect to the nucleon distribution function: 
\begin{align}
\frac{\delta \mathcal E}{\delta f_N({\bf k})}
&=
\frac{\partial \mathcal E}{\partial n_N}
\frac{\delta n_N}{\delta f_N({\bf k})}
+
\frac{\partial \mathcal E}{\partial \tau_N}
\frac{\delta \tau_N}{\delta f_N({\bf k})}
=
g_N\left(\frac{\partial \mathcal E}{\partial n_N}
+
k^2
\frac{\partial \mathcal E}{\partial \tau_N}\right),
\end{align}
where we have used
\begin{equation}
\frac{\delta n_N}{\delta f_N({\bf k})} = g_N,
\qquad
\frac{\delta \tau_N}{\delta f_N({\bf k})} = g_Nk^2 .
\end{equation}
The mean field potential energy 
and Landau effective mass are 
related to the momentum-independent 
and momentum-dependent parts of 
the functional derivative, respectively: 
$U_N=\partial\mathcal{E}/\partial n_N$, and 
$m_N^*=(\partial\mathcal{E}/\partial \tau_N)^{-1}/2$.

Thermal pions also modify the abundances of other particles
in the plasma and hence the DP rates in various processes. 
To account for these effects in the SFHo-18.8 calculation,
we estimate the changes in particle abundances
using the one-zone treatment of Ref.~\cite{Fore:2019wib}
and use the resulting density ratios to modify
the SFHo-18.8 profiles.
In this one-zone calculation of particle abundances,
we neglect neutrino contributions,
following Ref.~\cite{Fore:2019wib}. 
We first repeat the analysis underlying
Fig.~2 of Ref.~\cite{Fore:2019wib}, 
using a one-zone model with $T=30$ MeV, 
for the range of $10^{-3} \leq n_B/n_0 \leq 2.2$, 
where $n_B=n_p+n_n$ is the baryon number density 
and $n_0 = 0.16\ {\rm fm^{-3}}$. 
We compute the number densities 
for various particles as follows:  
For electrons and muons, we compute 
the number density $n$ via
\begin{equation}
    n(\mu, T) =g \int \frac{d^3p}{(2\pi)^3} f
    = g \int \frac{d^3p}{(2\pi)^3}
    \left[\exp \left( \frac{\sqrt{p^2+m^2}-\mu}{T} \right) +1 \right]^{-1}, 
\end{equation}
where 
$g=2$ is the internal degree of freedom, and 
$f$ is the occupation function. 
For neutrons and protons, we use the occupation function
in Eq.~\eqref{eq:nucleon:distribution},
with $m_N^\ast$ and $U_N$ obtained from
Eq.~\eqref{eq:energy:density:1} as described above.
To compute the number density of 
negatively charged pions, we use 
Eq.~(6) of Ref.~\cite{Fore:2019wib}, 
which used 
the Boltzmann distribution and 
included the pion-nucleon interactions. 
The chemical potentials of different particles 
in the plasma are related to each other 
via beta equilibrium 
(see e.g., Ref.~\cite{Shapiro:1983du}). 
In a plasma without pions, 
namely plasma with the four particles 
($e^\pm$, $\mu^\pm$, $n$, $p$),
the chemical equilibrium conditions and 
the electric charge-neutrality condition give
\be
    \mu_e=\mu_\mu =\mu_n-\mu_p, 
    \quad
    n_e+n_\mu=n_p.
    \label{eq:beta:equation:3}
\ee
In a plasma involving pions, 
namely a plasma with ($e^\pm$, $\mu^\pm$, $\pi^\pm$, $n$, $p$), 
these two conditions lead to
\be
    \mu_\pi=\mu_e=\mu_\mu=\mu_n-\mu_p,\quad 
   n_\pi+n_e+n_\mu=n_p. 
    \label{eq:beta:equation:4}
\ee
Together with a specified baryon number density,
these equilibrium and charge-neutrality conditions determine
the particle abundances with and without pions.

To apply this calculation to the SFHo-18.8 model,
we solve Eqs.~\eqref{eq:beta:equation:3}
and \eqref{eq:beta:equation:4} separately at $T=30$ MeV,
imposing $n_p+n_n=n_B(r)$ at each radius $r$,
where $n_B(r)$ is the baryon number density in the SFHo-18.8 model.
We denote the resulting number densities with and without pions
by $n_i^{r}$ and $n_i^{ro}$, respectively.
For $i=(e^\pm,\mu^\pm,n,p)$, we then modify
the original SFHo-18.8 profiles according to
\begin{equation}
    n_i'=\frac{n_i^{r}}{n_i^{ro}}n_i,
\label{eq:numer:density:modify}
\end{equation}
where $n_i$ and $n_i'$ are the original and modified
SFHo-18.8 number densities, respectively.
For the pion profile, we use
$\mu'_{\pi^-}=\mu'_n-\mu'_p$,
where $\mu'_n$ and $\mu'_p$ are the chemical potentials
corresponding to the modified neutron and proton number densities.

Using these modified profiles, we compute
the LESN constraints 
by including DP production and absorption 
in pionic processes. 
Fig.~\ref{fig:ConstraintsonDP:withpion} shows the LESN constraint on DPs, 
where DP production and absorption via four channels (and 
their inverse processes) are considered: 
(1) lepton-antilepton coalescence,
(2)  proton bremsstrahlung, 
(3)  semi-Compton scattering, 
and 
(4)  pionic processes.

By additionally including the pionic processes for the 
DP production and absorption channels, 
the LESN constraints exclude a much larger region of parameter 
space than previous analysis where such processes 
are not considered. 
In particular, the LESN constraints with pionic processes considered  
probe new parameter space at the lower edge of the exclusion contour 
in the mass range of 130--200 MeV, 
where the pionic processes dominate DP production, 
as shown in Fig.~\ref{fig:productionrates}.

For comparison, we also recompute the SN explosion 
constraints presented in Ref.~\cite{Shin:2022ulh}, 
using the following expression:
\begin{equation}
\sum_{a=T,L}
\frac{1}{\rho}
\int_{m_{A'}}^\infty
d\omega
\frac{dN_a^\pi}{dVdtd\omega}
\omega
\left(
e^{-\Gamma r_\mathrm{far}}
-
e^{-\Gamma r_\mathrm{env}}
\right)
<
10^{17}
~
\mathrm{erg\,g}^{-1}\,
\mathrm{s}^{-1},
\label{eq:snexplosion:pion}
\end{equation}
where
$dN_a^\pi/(dVdtd\omega)$
is the DP production rate
for $\pi^-p\rightarrow nA'$ given by
Eq.~(\ref{eq:pion:production:main}),
$\Gamma=\epsilon^2\alpha m_{A'}^2(1+2m_e^2/m_{A'}^2)
\sqrt{1-4m_e^2/m_{A'}^2}/(3\omega)$
is the vacuum DP decay rate
for $A'\rightarrow e^+e^-$,
and
$r_\mathrm{far}=10^3~$km
($r_\mathrm{env}=10^9~$km)
is the shock radius
(progenitor radius).
Note that
a heating rate of $10^{17}
~
\mathrm{erg\,g}^{-1}\,
\mathrm{s}^{-1}$ corresponds to 
an explosion energy of $\sim$ 1~B, 
for a SN core with $\sim 1.4$ solar mass 
and a time duration of $\sim$ 3~seconds.
Note that Ref.~\cite{Shin:2022ulh}
estimated the decay rate
at $\langle\omega\rangle=200~$MeV. 
The blue solid curve in Fig.~\ref{fig:ConstraintsonDP:withpion}
shows our SN explosion constraints, 
by considering DP production only via 
the pionic process and DP absorption only via  
the decay $(A'\to e^+e^-)$. 
This follows the same treatment as that in Ref.~\cite{Shin:2022ulh}. 
To do so,
we adopt the temperature $T=30$ MeV
and mass density $\rho=\rho_{\rm sat}\simeq 2.6\times10^{14}~\mathrm{g\,cm^{-3}}$
used in the one-zone model of Ref.~\cite{Shin:2022ulh}.
To obtain the chemical potentials 
for the five particles 
($e^\pm$, $\mu^\pm$, $\pi^\pm$, $n$, $p$) 
in the plasma, we solve 
Eq.~\eqref{eq:beta:equation:4} together with  
$n_p+n_n=n_0$, 
where $n_0=0.16~\mathrm{fm}^{-3}$ is 
the nuclear saturation density. 
This leads to $\mu_\pi=116~$MeV. 
Note that Ref.~\cite{Shin:2022ulh}
used a larger value $\mu_\pi=200~$MeV, 
which then results in a much larger DP production rate than ours.

\section{Real and imaginary parts of the electromagnetic polarization function}
\label{app:polarization:tensor}

In this appendix, we compute the real and imaginary
parts of the electromagnetic polarization functions, 
which enter the effective photon-DP mixing in the plasma. 
For on-shell DP production, one has $K^2=m_{A'}^2>0$,
and thus one needs to evaluate the photon self-energy 
in the time-like region. 
Similarly, in our previous study of LESN constraints on millicharged particles
(MCPs)
\cite{Li:2024pcp}, 
the virtual photon mediating MCP pair production carries time-like four-momentum, 
with $K^2\geq 4m_\chi^2$. 
For both the on-shell DP production and the MCP pair-production, 
the photon is generally off-shell with respect to 
the in-medium photon dispersion relation, 
$K^2={\rm Re}\Pi_{T,L}$. 
For the real parts of the polarization functions, we adopt the expressions of Ref.~\cite{Braaten:1993jw}, which are derived using an approximation appropriate for on-shell photons in the plasma. 
Here, we examine whether this approximation remains valid 
in the off-shell region relevant to DP production. 
A similar analysis was given in our previous study of LESN constraints 
on millicharged particles \cite{Li:2024pcp}, 
where a one-zone SN core model was used. 
Here, we extend this analysis to the SFHo-18.8 SN model 
over the range of DP masses considered in this work.

\subsection{The real part of the electromagnetic polarization function}
\label{sec:polarization:tensor}

The real part of the 
electromagnetic polarization tensor, 
$\Pi^{\mu\nu}$, 
can be decomposed as 
\be
{\rm Re}\Pi^{\mu\nu} = 
{\rm Re}\Pi_T 
P_T^{\mu\nu} 
+ 
{\rm Re}\Pi_L
P_L^{\mu\nu}. 
\ee  
The real parts of the polarization functions 
can be determined by forward Compton scattering at leading order. 
In Ref.~\cite{Braaten:1993jw}, analytic approximations are obtained for 
the real part of the polarization functions 
in three different regimes
for electrons: 
(1) the classical limit
(nonrelativistic $T\ll m_e$ and nondegenerate $m_e-\mu_e\gg T$), 
(2) the degenerate limit
(low temperature $T\ll \mu_e-m_e$), and 
(3) the relativistic limit
(either high temperature $T\gg m_e$ or
high density $\mu_e\gg m_e$).
In the SN core, 
the characteristic temperature is $T \sim 30\,\mathrm{MeV}$, 
and the electron chemical potential can be as large as 
$\mu_e \sim 250\,\mathrm{MeV}$ 
in the Garching SFHo-18.8 model. 
Both the degenerate limit and
the relativistic limit
are good approximations
to the SN core.
We find that
the relativistic limit provides
a better approximation to the SN core.
\footnote{For example,
the plasma frequency
in the relativistic limit
agrees more closely with 
the exact calculation
than the degenerate limit, 
for $T \sim 30\,\mathrm{MeV}$ and 
$\mu_e \sim 250\,\mathrm{MeV}$.}
The real parts of 
the polarization functions 
in the relativistic limit 
are given by 
\cite{Braaten:1993jw, raffelt_stars_2023}
\begin{align}
 {\rm Re}\Pi_{L}(\omega,k) & = 3\omega_p^2\frac{K^2}{k^2}\left(\frac{\omega}{2k}\ln\frac{\omega+k}{\omega-k}-1\right),
\label{eq:longitudinal:polarization:function:B}\\
 {\rm Re}\Pi_{T}(\omega,k) & = \omega_p^2\frac{3\omega^2}{2k^2}\left(1-\frac{\omega^2-k^2}{\omega^2}\frac{\omega}{2k}\ln\frac{\omega+k}{\omega-k}\right), 
\label{eq:transverse:polarization:function:B}
\end{align}
where 
\begin{equation}
\omega_p = \sqrt{\frac{4\alpha}{3\pi} 
\left(
\mu_e^2 + \frac{1}{3} \pi^2 T^2
\right)}, 
\end{equation}
is the plasma frequency in the relativistic limit.

Note that the above approximate formulas 
are obtained by neglecting 
the $(K^2)^2/4$ term in the denominator of 
Eq.~(A1) of Ref.~\cite{Braaten:1993jw}. 
This is well justified for on-shell photons, 
and at the same time removes unphysical contributions 
from $\gamma \to e^+e^-$ \cite{Braaten:1993jw}. 
Following our previous study \cite{Li:2024pcp}, we  
refer to this treatment 
as the on-shell approximation (OSA). 
However, caution is required when applying the OSA 
in the off-shell regime;
see Appendix~E of Ref.~\cite{raffelt_stars_2023}
and
Ref.~\cite{Scherer:2024uui} for detailed discussions. 
Recently, Ref.~\cite{Scherer:2024uui} 
computed the electromagnetic polarization tensor 
in the off-shell region by keeping  
the $(K^2)^2/4$ term. 
Ref.~\cite{Scherer:2024uui} found that, 
in both the high-$T$ and high-$\mu$ limits
(corresponding to the relativistic regime), 
the OSA agrees well with 
the full off-shell analysis.

\begin{figure}
    \centering
    \includegraphics[width=0.55\textwidth]{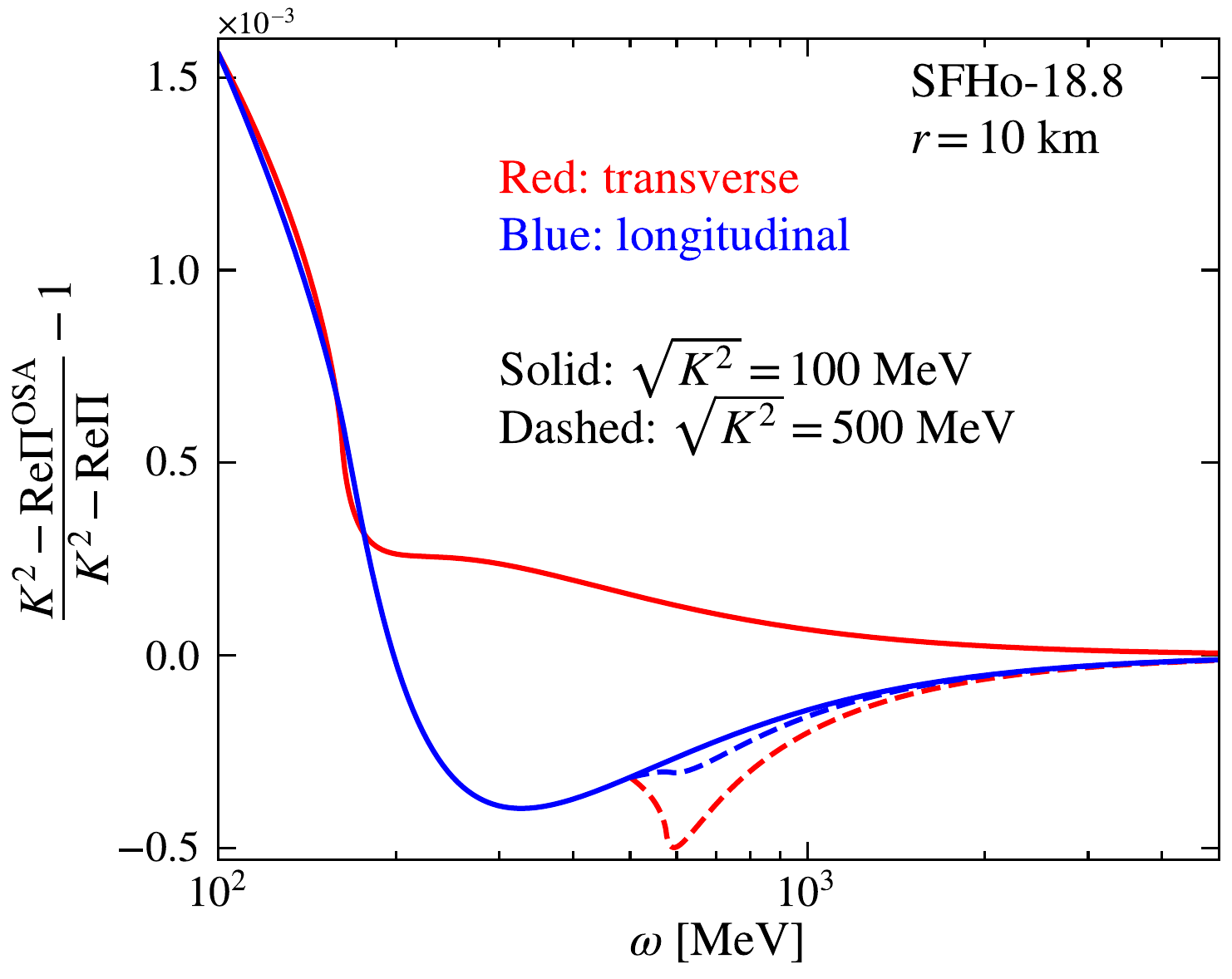}
    \caption{Deviation of $({K^2-\rm Re}\Pi^{\rm OSA})$ from $({K^2-\rm Re}\Pi)$
    for the transverse (red) and longitudinal (blue) photons at $r=10$ km. 
    The solid (dashed) curves correspond to $\sqrt{K^2}=100~(500)\,\mathrm{MeV}$.}
    \label{fig:ratio:realpart:polarization}
\end{figure}

To explicitly check the agreement, 
in Fig.~\ref{fig:ratio:realpart:polarization},
we compute the real part of the polarization function  
using two methods: 
(1) the OSA in the relativistic limit, 
with the result denoted by ${\rm Re}\Pi^{\rm OSA}$, and 
(2) the full analysis of Ref.~\cite{Scherer:2024uui}, 
with the result denoted by ${\rm Re}\Pi$. 
We use Eqs.~(4.1a) and (4.1b) of Ref.~\cite{Scherer:2024uui} 
to compute $\mathrm{Re}\Pi_{L}$ and $\mathrm{Re}\Pi_{T}$, 
respectively, 
for the timelike heavy photons considered in our analysis, 
which satisfy
$0<k/\omega<1$ and $\sqrt{K^2}/(2m_e^0)>1$.
Note that we use the vacuum electron mass $m_e^0$ 
for $\mathrm{Re}\Pi^\mathrm{OSA}$ 
and $\mathrm{Re}\Pi$.
Fig.~\ref{fig:ratio:realpart:polarization} shows that 
$(K^2-{\rm Re}\Pi^{\rm OSA})$ 
differs from
$(K^2-{\rm Re}\Pi)$ by $\lesssim 0.15$\% 
in the energy range of $\omega \leq 5$ GeV for
$\sqrt{K^2}=100$ MeV and $500$ MeV at $r=10$ km 
in the SFHo-18.8 model.  
Thus, the OSA accurately reproduces $(K^2-{\rm Re}\Pi)$ 
in the off-shell region relevant to our analysis.

\subsection{The imaginary part of the electromagnetic polarization function}

The imaginary part of the photon polarization function,  
which is related to photon absorption and emission 
in the plasma, is given by 
\cite{Weldon:1983jn}
\be
{\rm Im} \Pi = -\omega
\Gamma_{\rm damp} = -\omega 
(\Gamma_{\rm abs}-\Gamma_e), 
\label{eq:imaginarypart}
\ee
where 
$\Gamma_{\rm abs}$ ($\Gamma_e$) is the 
photon absorption (emission) rate. 
Since we compute on-shell DP 
absorption and emission in this work,  
we need to evaluate the 
imaginary part of the polarization function 
in the time-like regime. 
One can obtain the photon 
absorption and emission rates 
by setting $(\epsilon_m)_a=1$ in the corresponding  
DP expressions.

In our analysis, we have considered four different processes for the computation of the 
imaginary part of 
the photon polarization function. 
For all these processes, 
we use Eq.~\eqref{eq:abs:prod:appA} to compute the emission rate, 
where the differential production rate of the time-like photon
is obtained by setting $(\epsilon_m)_a=1$ in 
corresponding DP processes: 
we use Eq.~(\ref{eq:DP:rate:lepton:ann:final}) for 
lepton-antilepton coalescence process, 
Eq.~(\ref{eq:np:production:main}) for proton bremsstrahlung process, 
Eqs.~(\ref{eq:semicompton:energy:spectrum})
and
(\ref{eq:semicompton:energy:spectrum:classical})
for semi-Compton scattering process,
and
Eq.~(\ref{eq:pion:production:main}) for pionic process.

For the lepton coalescence 
and semi-Compton processes, 
we then 
use the detailed balance relation 
to obtain the absorption rate
so that 
\be
{\rm Im} \Pi=-\omega\left(e^{\omega/T}-1\right)
\Gamma_e. 
\ee
For the proton bremsstrahlung and pionic processes, 
we do not use the detailed balance relation, 
which is violated by the approximations used 
in computing the rates for these two processes. 
Instead, we use 
Eq.~(A.17) of Ref.~\cite{Chang:2016ntp} 
to obtain $\Gamma_{\rm abs}^a$ 
for the proton bremsstrahlung process, 
and Eq.~(\ref{eq:abs:pro:pion}) 
for the pionic process.

For the results shown in Fig.~\ref{fig:ConstraintsonDP}, 
we compute the imaginary part of 
the polarization function by including three contributions: 
inverse bremsstrahlung,
the decay of time-like virtual photons into lepton pairs, 
and semi-Compton process.
For the results shown in Fig.~\ref{fig:ConstraintsonDP:withpion}, 
we additionally include pionic process 
for the imaginary part of the polarization function.

\section{LESN constraints with the LS220-s18.88 model}
\label{sec:LS220}

\begin{figure}
    \centering
    \includegraphics[width=0.55\textwidth]{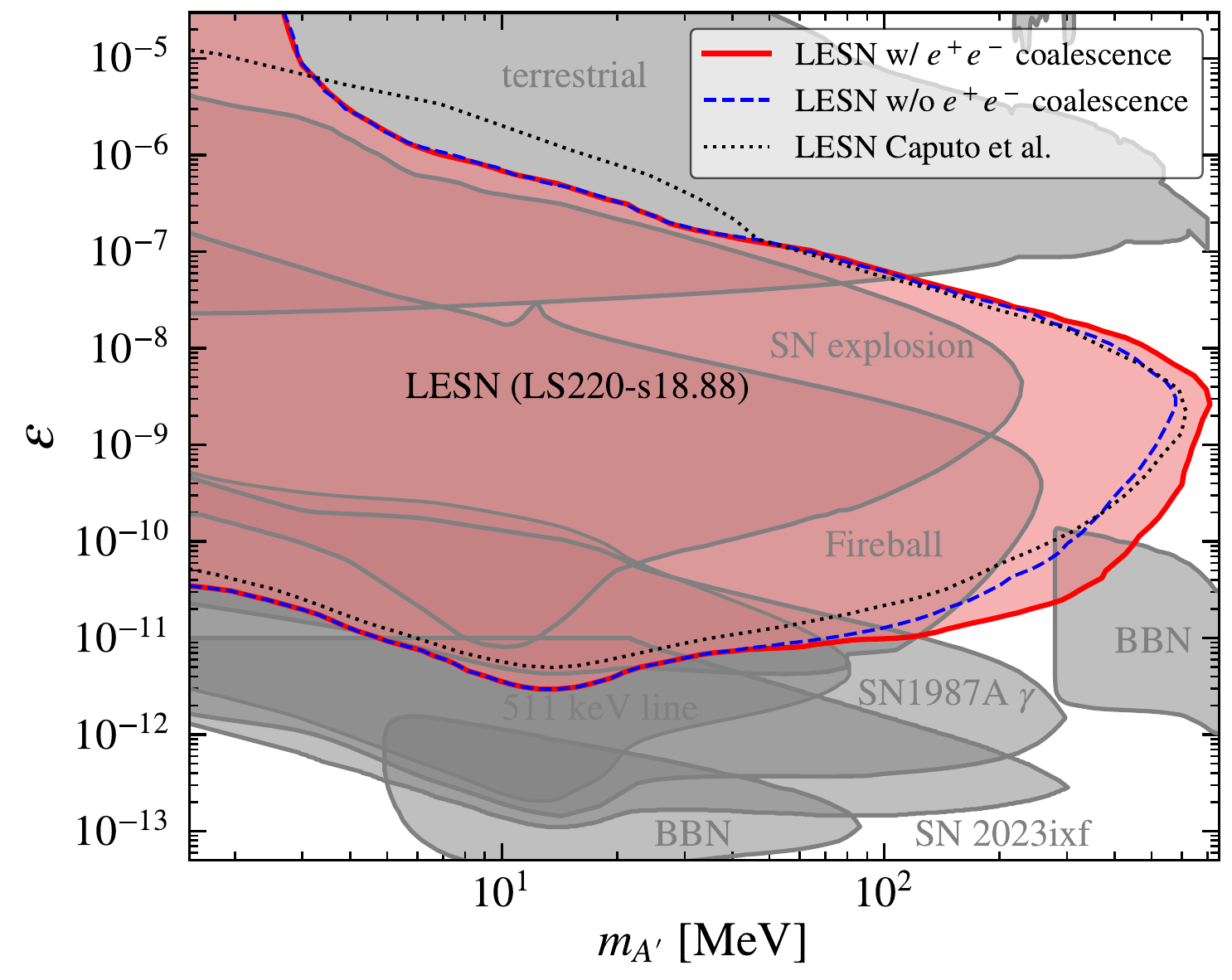}
    \caption{LESN constraints on DPs using the LS220-s18.88 profile: 
    the red solid curve shows the LESN limit  
    including proton bremsstrahlung, semi-Compton scattering 
    and $e^+e^-$ coalescence; 
    the blue dashed curve shows the LESN limit 
    including proton bremsstrahlung and semi-Compton scattering;  
    the black dotted curve is taken from  Ref.~\cite{Caputo:2025avc}, 
    where only proton bremsstrahlung and semi-Compton scattering were considered 
    as DP production channels.  
    }
    \label{fig:LS220}
\end{figure}

Recently, Ref.~\cite{Caputo:2025avc} derived LESN constraints on DPs, 
considering only proton bremsstrahlung and semi-Compton 
as DP production channels. 
Ref.~\cite{Caputo:2025avc} also adopted a different SN model,
the LS220-s18.88 model \cite{Bollig:2020phc}, 
which features higher temperatures than the SFHo-18.8 model used 
in our main analysis. 
For example, at the post-bounce time 
$t_{\rm pb}=1$ s, the maximum temperature 
in the SN core 
reaches $\sim 54$ (39) MeV for the LS220-s18.88 (SFHo-18.8) model. 
Since the LESN constraints depend on the SN model, 
a direct comparison of results obtained using different SN models 
would not allow us to isolate the effects of different DP production channels.
To make a consistent comparison with  Ref.~\cite{Caputo:2025avc} 
and to demonstrate the significant impact of the $e^+e^-$ coalescence channel 
on the LESN constraints,
we therefore also perform our analysis  
using the LS220-s18.88 model in this section.

Fig.~\ref{fig:LS220} shows 
the LESN constraints obtained using the LS220-s18.88 model. 
We evaluate the DP luminosity at $t_{\rm pb}=1$ s 
and take a time duration of 3 s. 
We compute the LESN constraints both with and without 
the $e^+e^-$ coalescence channel, 
which was not considered in Ref.~\cite{Caputo:2025avc}. 
As shown in Fig.~\ref{fig:LS220}, 
our limits obtained by including 
only the proton bremsstrahlung and semi-Compton processes 
are similar to those in Ref.~\cite{Caputo:2025avc}. 
We find that the $e^+e^-$ coalescence channel 
becomes dominant for DP masses $\gtrsim \mathcal{O}(100)$ MeV, 
and that its inclusion significantly expands the exclusion 
region at high masses.
Since the LS220-s18.88 model does not provide  
muon profiles, 
we only include the $e^+e^-$ coalescence channel here. 
Including the $\mu^+\mu^-$ coalescence channel 
could further 
expand the exclusion region at sufficiently high DP masses.

\normalem
\bibliography{ref.bib}{}
\bibliographystyle{utphys28mod}

\end{document}